# Euclidean tensor geometry bounds fidelity of post-selected circuits

Xiang Rao*

Yangtze University, Wuhan 430100, China.

*Corresponding author. Email: raoxiang0103@163.com; raoxiang@yangtzeu.edu.cn

**Abstract.** Planar and three-dimensional quantum processors increasingly combine mid-circuit measurement, classical feedforward, heralded post-selection, and coherent superpositions of shallow circuits, including linear combinations of unitaries (LCU) and branch-controlled operations, to overcome static light-cone limits. Existing entanglement invariants fail in this regime: bipartite von Neumann entropy is not monotone under post-selection, spatial Schmidt-rank cuts blow up extensively on multi-orientation superpositions, non-planar bipartitions saturate at depth $D = 1$, and tensor ranks or quantum functionals are blind to Euclidean distance beyond $n = 3$ and discontinuous in Hilbert-space norm. Building on recent results in Euclidean and arithmetic tensor geometry (OpenAI, 2026), we derive a Euclidean spectral fidelity law: any $K$-branch post-selected LCU approximating a shared-label target $Y$ obeys $F \leq \sum_{\mu=1}^{K} 2^{-(w(Y)-\mathcal{P}_d(T_\mu))/\Delta(P)}$, governed by the convex-hull mean width $\Delta(P)$, which scales as $O(\sqrt{n})$ in 2D and $O(n^{1/3})$ in 3D, and unchanged under joint-fidelity catalysis with finite-dimensional Bell or GHZ states. This bound forces exponential process-fidelity decay in 2D cross-quadrant routing, down to $F_{\text{ent}} \leq 0.432$ on $4 \times 4$ qubits and $8.5 \times 10^{-27}$ on $30 \times 30$, and exponential state-fidelity decay in 3D 4-GHZ webs, reaching $3.3 \times 10^{-11}$ on $12^3$ qubits. For CSS codes, parity-check spectral weights yield adaptive-LCU preparation bounds separating logical-zero $X$-stabilizer subgroup states of Bivariate Bicycle qLDPC codes (up to $2.91 \times$ matched folded toric codes, and persisting under 2D simulated-annealing layouts) and four finite hypergraph-product instances from $O(1)$ local surface and toric codes. In the coordinate-free setting, variational $\mathbb{R}^d$ embeddings certify single-copy qudit fidelity ceilings for plaquette-RVB states at $N \geq 6$, alongside a 12-site 3D icosahedral construction beating both the 2D circular limit $2/\pi$ and all 2047 bipartitions.

## Introduction

Quantum processors and simulators are scaling to hundreds of qubits across planar superconducting grids, reconfigurable 2D and 3D neutral-atom arrays hosting quantum low-density parity-check (qLDPC) codes, and high-dimensional qudit or $SU(N)$ ultracold-atom registers [1–5]. In these architectures, non-local connectivity, mid-circuit measurement, and heralded entanglement routing directly shape computational capability. To move beyond static Lieb–Robinson light cones [6–8], modern protocols combine adaptive shallow circuits with mid-circuit measurement and classical feedforward [9–12], coherent superpositions of shallow circuits such as linear combinations of unitaries (LCU) [13, 14] and fixed-circuit branch-controlled gate orders [15, 16], and resonating valence-bond (RVB) or multipartite GHZ wavefunctions [17–19].

Recent work has clarified both the power and the geometric cost of these primitives, yet a quantitative gap remains. Constant-depth adaptive circuits with mid-circuit measurement and feedforward bypass unitary Lieb–Robinson speed limits to prepare long-range GHZ and topological stabilizer states in $O(1)$ depth [9–12], and dynamic circuits have already generated long-range entanglement on planar superconducting hardware [4]. At the same time, while hypergraph-product and asymptotically good qLDPC codes achieve constant rate and superior distance scaling [20, 21], spatial trade-off theorems show that outperforming local planar codes requires long-range connectivity or deep syndrome-extraction circuits in $\mathbb{R}^2$ [22–25], motivating bilayer couplers and reconfigurable atom shuttling [1–3]. Existing qLDPC connectivity and static circuit-depth bounds, however, count graph separators, stabilizer interaction lengths, or exact Clifford depth rather than operational state or process fidelity. It has remained unclear whether combining coherent superpositions of shallow circuits with mid-circuit measurement, heralded post-selection, and finite-fidelity approximation can evade Euclidean spatial bottlenecks. Standard invariants break down simultaneously in this regime (Fig. 1A).

Many-body spatial bounds—from Lieb–Robinson light cones [6, 7] to entanglement area laws [26, 27]—rely on bipartite entanglement across spatial cuts $A:\overline{A}$. Under post-selection or local non-unitary filtering (SLOCC), bipartite von Neumann entropy loses monotonicity. Bipartite Schmidt rank stays SLOCC-monotone, yet behaves poorly under direct sums. Integrating $\log_2 \mathrm{rank}_\ell$ over planar lines $\ell(\theta, t)$ via the Cauchy–Crofton formula [28] on a coherent superposition $|\Psi\rangle = \sum_{\mu=1}^{K} \alpha_\mu |\psi_\mu\rangle$ or its flagged block-encoding $\bigoplus_\mu |\psi_\mu\rangle$ gives $\mathrm{rank}_\ell(\bigoplus_\mu |\psi_\mu\rangle) = \sum_\mu \mathrm{rank}_\ell(|\psi_\mu\rangle) \geq max_\mu \mathrm{rank}_\ell(|\psi_\mu\rangle)$, yielding the *integral of the pointwise maximum* $I_{\mathrm{Crofton}}^{\mathrm{rank}}(\bigoplus_{\mu=1}^{K} |\psi_\mu\rangle, P) \geq \frac{1}{2} \int_0^\pi d\theta \int_{-\infty}^{\infty} dt \, max_{1 \leq \mu \leq K} \log_2 \mathrm{rank}_{\ell(\theta,t)}(|\psi_\mu\rangle)$ . When branches orient entanglement along different axes, the pointwise maximum picks out the highest-crossing branch at every angle $\theta$, inflating $I_{\mathrm{Crofton}}^{\mathrm{rank}}$ by an extensive $\Omega(n)$ excess and collapsing the rate bound to the trivial ceiling (at least $1$). Meanwhile, non-planar checkerboard bipartitions have $\Theta(n)$ boundary edges and saturate at depth $D = 1$ under nearest-neighbor 2D or 3D gates.

Algebraic entanglement theory—linking single-copy SLOCC convertibility to tensor rank [29, 30] and asymptotic rates to Strassen's asymptotic spectrum [31, 32] and Christandl–Vrana–Zuiddam (CVZ) quantum functionals $F^\theta$ [33]—hits two different walls. It is distance-free: flattening ranks reduce to bipartition Schmidt ranks, slice and support ranks lack multiplicativity or geometric sensitivity, and $\log_2 F^\theta$ is vertex-additive on bipartite edges and multipartite GHZ hyperedges. As a result, it misses both the Euclidean crossing defect $\delta_\times > 0$ for $|I| = 2$ and convex-hull mean-width excess for $|I| \geq 3$ whenever $n \geq 4$. It is also discontinuous in Hilbert-space norm: an algebraic no-go ruling out unit-rate SLOCC does not stop a shallow circuit from approximating the target to high finite fidelity.

Recent mathematical preprints by OpenAI on Euclidean geometry in the asymptotic spectrum of tensors [34] and arithmetic tensor geometry [35] supply tools that resolve both issues. Beyond constructing Euclidean flat spectral functionals $H$ on placed tensors anchored at $P \subset \mathbb{R}^d$ and calibrated by normalized convex-hull mean widths $\Delta(I)$ [34], Ref. [35] establishes a sharp correlation inequality linking the supremum spectral potential $\mathcal{P}_d(X) := sup_H H(X)$ over $\mathbb{C}$ to the Frobenius cosine $\gamma = |\langle X, Y \rangle| / (\|X\|_F \|Y\|_F)$ whose square is the quantum fidelity $F$ (Theorem 8.3 and Corollary 8.4), controls simultaneous Frobenius and $2^Q$-divisible arithmetic errors (Theorem 8.1), and gives a Gaussian-cut formula evaluating $H(|\psi_C\rangle; P)$ for CSS stabilizer and qLDPC subgroup states directly from their parity-check matrices (Theorem A.1 and Proposition A.5). Conditional on Refs. [34, 35], combining the spectral sum law in Eq. (16.2) of Ref. [35] with Theorem 8.3 yields a *Euclidean spectral fidelity law* for shared-label targets (Theorem 2(i), Eq. (7)): for any shared-label target $Y$, any $K$-branch superposition $\sum_{\mu=1}^{K} \alpha_\mu T_\mu$, and any site-local linear post-selection $A = \bigotimes_{s \in P} A_s$ , the quantum fidelity obeys $F(A \sum_{\mu=1}^{K} \alpha_\mu T_\mu, Y) \leq \sum_{\mu=1}^{K} 2^{-(w(Y) - \mathcal{P}_d(T_\mu))/\Delta(P)} \leq K \cdot 2^{-(w(Y) - max_\mu \mathcal{P}_d(T_\mu))/\Delta(P)}$ (Fig. 1B). Because $\Delta(P) = O(\sqrt{n})$ in 2D and $O(n^{1/3})$ in 3D, any bulk spectral deficit of order $\Theta(n^{1+1/d})$ forces exponential fidelity decay $F \leq K \cdot$ $2^{-\Theta(n)}$, even with in-chip ancillas, adaptive feedforward, heralded post-selection, coherent branch control, and finite-dimensional Bell or GHZ catalysts.

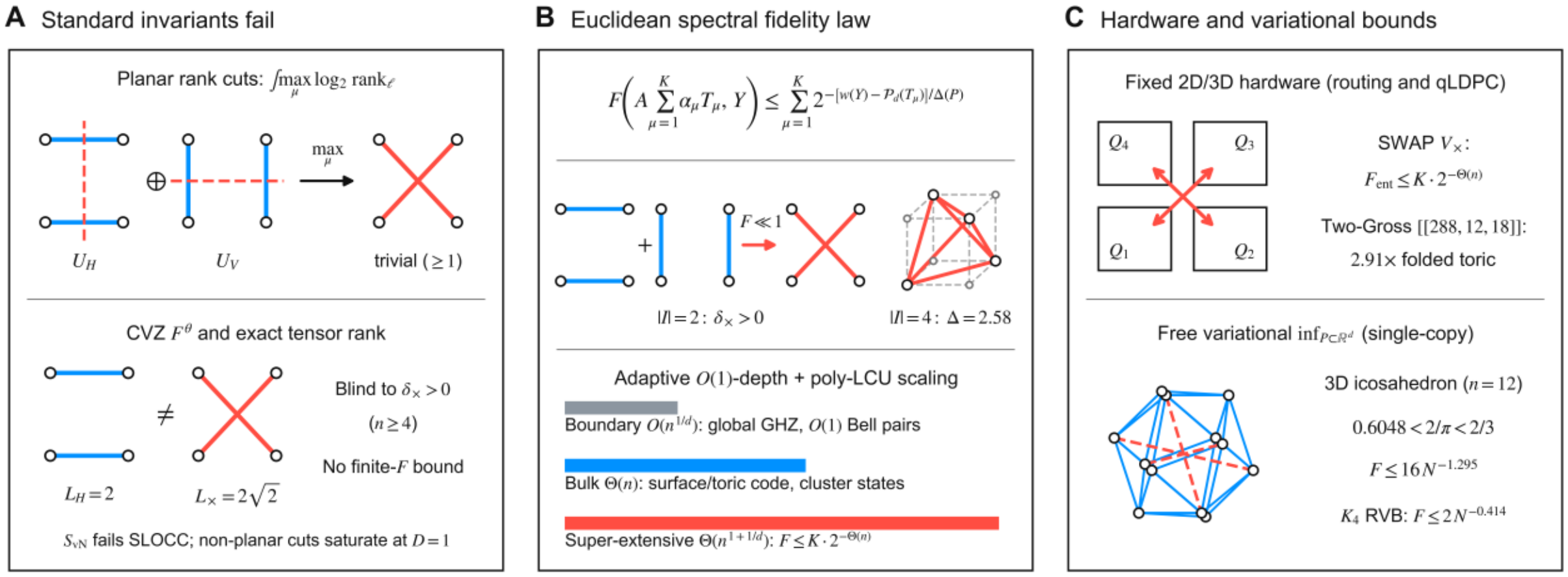

**Figure 1.** Geometric mechanism of the Euclidean spectral fidelity law, three-tier adaptive scaling hierarchy, and dual role of placement geometry $P \subset \mathbb{R}^d$. (A) Failure modes of standard invariants on finite-fidelity post-selected superpositions: across rotating planar cuts $\ell(\theta, t)$, Cauchy–Crofton rank integration evaluates the pointwise maximum across branches and incurs an $\Omega(n)$ blowup, while distance-free CVZ functionals $F^{\theta}$ and tensor rank miss $\delta_{\times} > 0$ for $n \geq 4$ and give no finite-fidelity bound. (B) Combining the Euclidean spectral area law with the correlation theorem yields Eq. (7) for both $|I| = 2$ crossings and $|I| \geq 3$ convex hulls, partitioning adaptive $O(1)$-depth plus polynomial-LCU circuits into boundary $O(n^{1/d})$, bulk $\Theta(n)$, and exponentially fidelity-suppressed super-extensive $\Theta(n^{1+1/d})$ regimes. (C) Dual operational roles: fixed 2D/3D hardware coordinates govern exponential process-fidelity decay for 2D cross-quadrant routing, parity-check spectral weights of Bivariate Bicycle qLDPC codes on folded-torus layouts reaching $2.91 \times$ the matched folded toric code for Two-Gross $[[288,12,18]]$, and 3D 4-GHZ webs (Theorems 2 and 4). Free variational embeddings $inf_{P \subset \mathbb{R}^d}$ yield single-copy qudit fidelity ceilings and the 12-site 3D icosahedral triple separation beating $2/\pi$ and all 2047 bipartitions (Theorem 3).

Here we develop this framework across fixed hardware geometries and coordinate-free variational embeddings. We begin by formalizing the fixed-$P$ axiom set $\mathcal{A}_P$, establishing the $n = 3$ planar CVZ realization and $n \geq 4$ CVZ no-go, proving an adaptive multi-body circuit bound calibrated by $\mathcal{P}_d(|\mathcal{J}(\text{CNOT}_{xy})\rangle) = \|x - y\|_2$ that absorbs classical feedforward and extends to mixed outputs, and organizing adaptive polynomial-LCU circuits into three scaling regimes (Theorem 1, Lemma 1, Corollaries 1–2). On 2D grids, we prove exponential process-fidelity decay for cross-quadrant SWAP and transversal $\text{CNOT}_{\times}$ routing, and apply the $\mathbb{F}_2$ Gaussian-cut formula to separate Bivariate Bicycle [3] and finite hypergraph-product [20] qLDPC code states from local 2D surface and toric codes (Theorem 2). In the coordinate-free SLOCC setting, a variational $\mathbb{R}^d$ fidelity principle identifies the planar square as uniquely optimal for $K_4$, bounds single-copy $N$-qudit plaquette-RVB states for $N \geq 6$, and yields a 12-site 3D icosahedral separation beating both $2/\pi$ and all 2047 bipartitions (Theorem 3). Finally, we build purely multipartite ($|I| = 3,4$) convex-hull fidelity obstructions with zero Bell pairs on 2D hexagons, 3D cubes, and 3D cubic lattices, forcing exponential 4-GHZ-web fidelity decay even when every 3D hyperplane cut is vacuous (Theorem 4).

## Results

## Axiomatic Euclidean spectral framework, correlation fidelity law, and adaptive scaling hierarchy

**Definition 1 (Placed quantum tensor, SLOCC restriction, degeneration, and quantum fidelity).** Let $P = \{p_1, \ldots, p_n\} \subset \mathbb{R}^d$ be a finite set of site coordinates, with each site $s \in P$ carrying a finite-dimensional local Hilbert space $\mathcal{H}_s$. A *placed quantum tensor* $T \in \bigotimes_{s \in P} \mathcal{H}_s$ represents either an $n$-party pure state $|\psi\rangle$ or an $n$-site circuit operator $U: \bigotimes_{s \in P} \mathcal{H}_s^{\text{in}} \to \bigotimes_{s \in P} \mathcal{H}_s^{\text{out}}$ via its placed Choi–Jamiołkowski tensor $|\mathcal{J}(U)\rangle := (U \otimes I) \bigotimes_{s \in P} |\Phi_s^+\rangle \in \bigotimes_{s \in P} (\mathcal{H}_s^{\text{out}} \otimes \mathcal{H}_s^{\text{in}})$. For placed tensors $T_1, T_2$ on $P$: We write $T_1 \leq_P T_2$ for *exact placed SLOCC restriction* if $T_1 = (\bigotimes_{s \in P} A_s) T_2$ for local linear maps $A_s: \mathcal{H}_s^{(2)} \to \mathcal{H}_s^{(1)}$ [29, 30]. We write $T_1 \trianglelefteq_P T_2$ for *algebraic degeneration* or *border rank* if $(\bigotimes_{s \in P} A_s(\varepsilon)) T_2 = \varepsilon^e T_1 + O(\varepsilon^{e+1})$ as $\varepsilon \to 0$ for polynomial local maps $A_s(\varepsilon)$ [31, 36]. For any two nonzero placed tensors $X, Y$ of the same local dimensions, their squared Frobenius cosine defines the scale-invariant *quantum fidelity*

$$F(X, Y) := \frac{|\langle X, Y \rangle|^2}{\|X\|_F^2 \|Y\|_F^2} \in [0,1]. \quad (1)$$

For pure states $X = |\psi\rangle, Y = |\phi\rangle$, $F(X, Y) = |\langle\psi|\phi\rangle|^2 / (\|\psi\|^2 \|\phi\|^2)$ is the state fidelity. For $n$-qudit unitaries $X = |\mathcal{J}(U)\rangle, Y = |\mathcal{J}(V)\rangle$, $F(X, Y) = |\text{Tr}(U^\dagger V)|^2 / r^{2n} = F_{\text{ent}}(U, V)$ is the entanglement, or process, fidelity. In both cases, $F(X, Y)$ is invariant under all site-local unitaries $\bigotimes_{s \in P} W_s$. The asymptotic placed SLOCC and degeneration rates are defined in Strassen's sense [31, 32] as $R_{\text{SLOCC}}(T_1 \to T_2) := sup\{K/N : T_2^{\otimes K} \leq_P T_1^{\otimes N}\} \leq R_{\text{SLOCC}}^{\text{deg}}(T_1 \to T_2) := sup\{K/N : T_2^{\otimes K} \trianglelefteq_P T_1^{\otimes N}\}$.

For any nonempty subset $I \subseteq P$ and integer $r \geq 2$, let $\langle r \rangle_I := \sum_{a=1}^r \bigotimes_{s \in I} |a\rangle_s$ denote the $r$-level generalized GHZ copy tensor on $I$, and let $\Delta(I)$ denote the normalized mean width of $\text{conv}(I)$ in $\mathbb{R}^d$, normalized so that $\Delta(\{x, y\}) = \|x - y\|_2$:

$$\Delta(I) := \frac{1}{c_d} \mathbb{E}_{u \sim S^{d-1}} [max_{x \in I} \langle u, x \rangle - min_{x \in I} \langle u, x \rangle] = \sqrt{2\pi} \mathbb{E}_{g \sim \mathcal{N}(0, I_d)} [max_{x \in I} g \cdot x], \quad (2)$$

where $c_d = \Gamma(d/2) / (\sqrt{\pi} \Gamma((d+1)/2))$. In $\mathbb{R}^2$, $\Delta(I) = \frac{1}{2} \text{Per}(\text{conv}(I))$ [28]. In $\mathbb{R}^3$, $\Delta(I) = \frac{1}{2\pi} \sum_e \ell_e (\pi - \theta_e)$. On any $d$-dimensional box $\prod_{j=1}^d [0, L_j]$, $\Delta = \sum_{j=1}^d L_j$ identically. For any tensor product of shared labels $Y = \bigotimes_\nu \langle q_\nu \rangle_{P_\nu}$ on $P$, or any tensor locally unitarily equivalent to $Y$ such as products of Bell pairs, GHZ states, $\text{CNOT}$, or $\text{SWAP}$ Choi tensors, its Euclidean spectral weight is $w(Y) := \sum_\nu \Delta(P_\nu) \log_2 q_\nu$.

**Definition 2 (Axiom Set $\mathcal{A}_P$ and flat spectral supremum $\mathcal{P}_d$).** For a fixed finite placement $P \subset \mathbb{R}^d$ with $\Delta(P) > 0$, a functional $H: \mathcal{T}(P) \to \mathbb{R}_{\geq 0}$ on complex placed tensors of arbitrary finite local dimensions satisfies *Axiom Set* $\mathcal{A}_P$ if $H(T) = \Delta(P) \log_2 \phi_P(T)$ for a point $\phi_P$ in Strassen's asymptotic spectrum obeying: (A1) Tensor-product additivity: $H(T_1 \otimes T_2) = H(T_1) + H(T_2)$. (A2) SLOCC and degeneration monotonicity: $T_1 \leq_P T_2$ (or $T_1 \trianglelefteq_P T_2$) $\Longrightarrow H(T_1) \leq H(T_2)$. (A3) Placed direct-sum law: $H(T_1 \oplus T_2) = \Delta(P) \log_2 (2^{H(T_1)/\Delta(P)} + 2^{H(T_2)/\Delta(P)})$. (A4) Euclidean mean-width calibration: $H(\langle r \rangle_I) = \Delta(I) \log_2 r$ for all $\emptyset \neq I \subseteq P$ and $r \geq 2$. We denote by $\mathcal{P}_d(T) := sup_H H(T)$ the pointwise supremum over all compatible ordinary flat spectral functionals $H$ on $\mathbb{R}^d$ over $\mathbb{C}$ [35]. By (A1)–(A4), $\mathcal{P}_d(Y) = w(Y)$ on every product of shared labels, $\mathcal{P}_d$ is monotone under $\leq_P$ and $\trianglelefteq_P$, subadditive under $\otimes$ with $\mathcal{P}_d(T^{\otimes m}) = m \mathcal{P}_d(T)$, and obeys the exact sum law (Ref. [35], Eq. (16.2))

$$\mathcal{P}_d \left( \sum_{\mu=1}^K \alpha_\mu T_\mu \right) \leq \Delta(P) \log_2 \left( \sum_{\mu=1}^K 2^{\mathcal{P}_d(T_\mu)/\Delta(P)} \right) \leq max_{1 \leq \mu \leq K} \mathcal{P}_d(T_\mu) + \Delta(P) \log_2 K. \quad (3)$$

**Theorem 1 (Spectral existence, $n = 3$ planar threshold, sharp fidelity correlation, and CSS code calibration).** (i) Unconditional $n = 3$ realization and $n \geq 4$ CVZ no-go. On any planar triangle $P = \{p_1, p_2, p_3\} \subset \mathbb{R}^2$ with cyclic Crofton weights $\mu_1 = \frac{b+c-a}{2}$, the functional $E_P^{\mathrm{QF}}(T) := \Delta(P)\log_2 F^{\theta(P)}(T)$ built from the CVZ quantum functional [32, 33] realizes $\mathcal{A}_P$ directly, and on a unit equilateral triangle separates $|W_3\rangle$ at $1.3774$ from $|\mathrm{GHZ}_3\rangle$ at $1.5000$. Conversely, for any $P \subset \mathbb{R}^2$ containing four points in convex cyclic order $p_1p_2p_3p_4$, no vertex-additive functional $f(I) = \sum_{i \in I} w_i$, and hence no scaled CVZ functional $c\log_2 F^\theta$, can satisfy (A4), because of the positive planar crossing defect $\delta_\times := (\|p_1 - p_3\|_2 + \|p_2 - p_4\|_2) - (\|p_1 - p_2\|_2 + \|p_3 - p_4\|_2) > 0$. (ii) Euclidean flat existence and sharp quantum fidelity correlation. By Theorem 1.1 of Ref. [34] and Theorems 5.8 and 8.3 and Corollary 8.4 of Ref. [35], modular spectral $d$-flats exist for every dimension $d \geq 1$ and extend to compatible complex flat spectral functionals on $\mathbb{R}^d$ satisfying $\mathcal{A}_P$. For any target $Y$ locally unitarily equivalent to a product of shared labels on $P \subset \mathbb{R}^d$ and any nonzero complex tensor $X$ on $P$ of the same format with quantum fidelity $F(X, Y) > 0$,

$$\mathcal{P}_d(X) + \Delta(P)\log_2\left(\frac{1}{F(X,Y)}\right) \geq w(Y), \quad (4)$$

with sharp coefficient $\Delta(P)$. There also exists a fixed probability measure $\mu$ on ordinary $d$-flat spectral functionals over $\mathbb{C}$ whose averaged functional $\overline{H}(X) := \int H(X)d\mu(H)$ is additive under tensor products, $\overline{H}(X_1 \otimes X_2) = \overline{H}(X_1) + \overline{H}(X_2)$, and satisfies $\overline{H}(X) + \Delta(P)\log_2(1/F(X, Y)) \geq w(Y)$ simultaneously for all such targets $Y$. (iii) Exact evaluation on CSS and abelian qLDPC code states. By Theorem A.1 of Ref. [35], for any finite abelian subgroup code $C \leq \prod_{s \in P} A_s$, and in particular any CSS stabilizer or qLDPC code state $|\psi_C\rangle \propto \sum_{c \in C} \bigotimes_{s \in P} |c_s\rangle$, every flat spectral functional $H$ agrees identically with the Gaussian–Crofton entanglement entropy integral:

$$H(|\psi_C\rangle) = \mathcal{P}_d(|\psi_C\rangle) = \frac{\sqrt{2\pi}}{2} \mathbb{E}_{g \sim \mathcal{N}(0, I_d)} \int_{\mathbb{R}} \log_2 r_{T_C}(\{s \in P : g \cdot s > t\})dt. \quad (5)$$

**Lemma 1 (Placed tensor-network bound and in-chip ancilla closure).** If a placed tensor network on $P \subset \mathbb{R}^d$ with hyperedges $E$ on subsets $S_e \subseteq P$ of bond dimensions $r_e \geq 2$ realizes $T$, then $T \leq_P \bigotimes_{e \in E} \langle r_e \rangle_{S_e}$ and $\mathcal{P}_d(T) \leq \sum_{e \in E} \Delta(S_e)\log_2 r_e$. Because each site $s \in P$ may carry an arbitrary finite-dimensional local Hilbert space $\mathcal{H}_s$, this bound automatically subsumes all in-chip ancillas within $P$.

**Corollary 1 (Adaptive multi-body circuit, neutral-atom shuttling, and exact Choi-CNOT bound).** Let $\mathcal{C}$ be an adaptive quantum circuit on an $n$-qudit processor $P \subset \mathbb{R}^d$ with local dimension $r \geq 2$, composed of arbitrary single-site gates, in-chip ancillas, mid-circuit measurements, and non-local adaptive classical feedforward. On each measurement trajectory $k$ occurring with probability $p_k > 0$, let $K_k$ denote the corresponding Kraus operator and let $B_k := \sum_{m=1}^{M_k} \Delta(S_m^{(k)})\log_2 r_m^{(k)}$ be its multi-site gate budget, where each gate $g_m^{(k)}$ acts on $S_m^{(k)} \subseteq P$ with operator-Schmidt rank $r_m^{(k)}$. Setting $|\psi_k\rangle := K_k|0\rangle^{\otimes n}/\sqrt{p_k}$, every trajectory $k$ obeys $\mathcal{P}_d(|\psi_k\rangle), \mathcal{P}_d(|\mathcal{J}(K_k)\rangle) \leq B_k$, which separates four operational regimes: *(a) Exact deterministic preparation*, with $\mathcal{K}_{\mathrm{succ}} = \{k : p_k > 0\}$, and *(b) exact heralded pure-state or unitary preparation*, where $K_k|0\rangle^{\otimes n} \propto |\psi\rangle$ or $K_k \propto U$ on a nonempty set $\mathcal{K}_{\mathrm{succ}}$:

$$max(\mathcal{P}_d(|\psi\rangle), \mathcal{P}_d(|\mathcal{J}(U)\rangle)) \leq min_{k \in \mathcal{K}_{\mathrm{succ}} : p_k > 0} B_k. \quad (6)$$

*(c) Post-selected pure-state or unitary approximation*: heralding on a specific trajectory $k$ with $p_k > 0$ whose output $|\psi_k\rangle$ or $K_k$ approximates a shared-label target $Y$ at finite fidelity is governed by that trajectory's own budget $B_k$ via Eq. (4). *(d) Mixed-state or CPTP-channel approximation after discarding $k$:* when outputting $\rho = \sum_k p_k \mid \psi_k\rangle\langle\psi_k \mid$ or $\mathcal{E}(\rho) = \sum_k K_k \rho K_k^\dagger$ against a pure target $|\phi\rangle$ or unitary $V$, convexity of fidelity yields $F(\rho, |\phi\rangle\langle\phi|) = \sum_k p_k F(\mid \psi_k\rangle, |\phi\rangle) \leq max_k F(\mid \psi_k\rangle, |\phi\rangle)$ and $F_{\text{ent}}(\mathcal{E}, V) = \sum_k \frac{\|K_k\|_F^2}{r^n} F(\mid \mathcal{J}(K_k)\rangle, |\mathcal{J}(V)\rangle) \leq max_k F(\mid \mathcal{J}(K_k)\rangle, |\mathcal{J}(V)\rangle)$, because $\sum_k K_k^\dagger K_k = I$ implies $\sum_k \| K_k \|_F^2 / r^n = 1$. Finite-fidelity bounds therefore apply using the *worst-trajectory* budget $max_k B_k$ rather than $min_k B_k$. In particular, three concrete bounds follow. First, a depth-$D$, range-$\xi$ two-site circuit obeys $\mathcal{P}_d(|\mathcal{J}(U)\rangle) \leq D\xi n \log_2 r$. Second, $|\mathcal{J}(\text{SWAP}_{xy})\rangle \cong \langle r^2 \rangle_{\{x,y\}}$ achieves exact equality $\mathcal{P}_d(|\mathcal{J}(\text{SWAP}_{xy})\rangle) = 2\|x - y\|_2 \log_2 r$. Third, a two-qubit Rydberg $\text{CNOT}_{xy}$ or $\text{CZ}_{xy}$ gate satisfies $|\mathcal{J}(\text{CNOT}_{xy})\rangle \cong \langle 2 \rangle_{\{x,y\}}$ up to local unitaries, achieving exact equality $\mathcal{P}_d(|\mathcal{J}(\text{CNOT}_{xy})\rangle) = \|x - y\|_2$ and bounding any adaptive $\text{CNOT}/\text{CZ}$ circuit by its total Euclidean shuttling or wire length $\sum_m \| x_m - y_m \|_2$.

*Proof.* Fix any successful trajectory $k \in \mathcal{K}_{\text{succ}}$ with $p_k > 0$. The post-selected Kraus operator satisfies $K_k |0\rangle^{\otimes n} = \sqrt{p_k} |\psi\rangle$, or $K_k = \sqrt{p_k} U$ in the unitary case. With $k$ fixed, every non-local classically conditioned single-site feedforward gate at any distant site $s' \in P$ collapses into a fixed local linear operator on $\mathcal{H}_{s'}$, and every mid-circuit measurement projector collapses into a fixed local bra at its site $s \in P$. Contracting chronological legs and in-chip ancillas locally at each site yields $|\mathcal{J}(U)\rangle \leq_P \bigotimes_m \langle r_m^{(k)} \rangle_{S_m^{(k)}}$ and $|\psi\rangle \leq_P |\mathcal{J}(U)\rangle$. Applying Lemma 1 then gives Eq. (6). For the $\text{CNOT}$ calibration, $|\mathcal{J}(\text{CNOT}_{xy})\rangle = |00\rangle_x |\Phi^+\rangle_y + |11\rangle_x |\Psi^+\rangle_y$ is locally unitarily equivalent to $\langle 2 \rangle_{\{x,y\}}$.

**Corollary 2 (Scaling regimes for adaptive circuits).** On a $d$-dimensional processor $P = [0, L - 1]^d$ with $n = L^d$ and $\Delta(P) = d(n^{1/d} - 1) = \Theta(n^{1/d})$, any polynomial-branch LCU ($K = \text{poly}(n)$) of $O(1)$-depth, $O(1)$-range adaptive circuits obeys $\mathcal{P}_d \leq O(n)$. Quantum states and unitaries thus fall into three regimes (Table 1): *Boundary* ($w = O(n^{1/d})$, e.g., global GHZ states or $O(1)$ Bell pairs), achievable in $O(1)$ adaptive depth [9, 11]; *Bulk* ($w = \Theta(n)$, e.g., toric-code, cluster, and local RVB states), also achievable in $O(1)$ adaptive depth; and *Super-extensive* ($w = \Theta(n^{1+1/d})$, e.g., $V_\times^{(L/2)}$, transversal qLDPC $\text{CNOT}_\times$, and 3D 4-GHZ webs), where any $O(1)$-depth adaptive polynomial-LCU circuit suffers *exponential fidelity decay* $F \leq K \cdot 2^{-\Theta(n)}$.

**Table 1.** Correspondence between quantum computing primitives and Euclidean/arithmetic tensor geometry.

| Quantum Computing Primitive | Euclidean / Arithmetic Tensor Geometry | Operational Law |
| --- | --- | --- |
| $\text{CNOT}_{xy}$ / $\text{CZ}_{xy}$ wire | Edge length $\Delta(\{x, y\}) = \Vert x - y \Vert_2$ | Exact wire/shuttling budget (Cor. 1) |
| $k$-body gate / $k$-GHZ hyperedge | Convex-hull mean width $\Delta(S_m) \log_2 r_m$ | Pure $\lvert I \rvert \geq 3$ fidelity witness (Thm. 4) |
| Mid-circuit meas. + feedforward | Fixed-trajectory local restriction $\leq_P$ | Subsumed via (A2) (Cor. 1) |
| $K$-branch coherent LCU / control | Direct-sum boundary cost $\Delta(P) \log_2 K$ | Reverses $\int max \rightarrow max \int$ (Eq. (3)) |
| Finite quantum fidelity $F(X, Y)$ | Squared Frobenius cosine $\gamma^2$ (Ref. [35], Thm. 8.3) | Decay $F \leq \sum_\mu 2^{-\Delta E_\mu / \Delta(P)}$ (Thm. 2) |
| Bell/GHZ catalysis $X \otimes C$ | Additive measure $\overline{H}(X \otimes C) = \overline{H}(X) + \overline{H}(C)$ | Catalysis-immune fidelity bound (Cor. 8.4) |
| CSS / qLDPC code state $\vert\psi_C\rangle$ | Exact $\mathbb{F}_2$ Gaussian–Crofton integral (Thm. A.1) | BB qLDPC vs. surface-code bound (Thm. 2(iv)) |

**Table 2.** Comparison of spatial and algebraic entanglement invariants under coherent superposition, post-selection, and finite-fidelity approximation.

| Invariant | SLOCC Monotone | Direct-Sum Law | $\Delta(I)$ ($n \geq 4$) | Finite-Fidelity Bound | Limitation |
|---|---|---|---|---|---|
| Von Neumann cuts $I_{\mathrm{Crofton}}^{\mathrm{vN}}$ | No | Yes | Yes | No (under SLOCC) | Local SLOCC filter increases $S_{\mathrm{vN}}$ |
| Spatial rank cuts $I_{\mathrm{Crofton}}^{\mathrm{rank}}$ | Yes | No | Yes | No | Integral of max $\Longrightarrow$ $\Omega(n)$ blowup |
| Bipartitions / flattenings | Yes | Weak | No | Only $K = 1$ cuts | Saturated at $D = 1$ for 2D/3D circuits |
| CVZ $F^{\theta}$ / slice & exact rank | Yes | Yes / No | No ($\delta_{\times} > 0$) | No (discontinuous) | Blind to crossings & finite fidelity |
| Euclidean spectral $\mathcal{P}_d, \overline{H}$ | Yes ($\leq_P, \trianglelefteq_P$) | Yes | Yes ($\forall \mathbb{R}^d$) | Yes ( $F \leq K \cdot 2^{-\Delta E/\Delta}$) | Shared-label targets; log2 K $\ll$ n |

## 2D exponential fidelity decay and exact parity-check spectral weights of real BB qLDPC codes

We now apply Theorem 1(ii)–(iii) to two 2D hardware problems. The first is finite-fidelity process approximation of cross-quadrant physical routing, comparing $V_{\times}^{(L/2)}$ SWAP networks and physical transversal $\mathrm{CNOT}_{\times}$ arrays against Manhattan-budget branches $U_H^{(L/2)}, U_V^{(L/2)}$ on $n/4$ stride-$w$ squares $Q_{ij}^{(w)}$. The second is parity-check evaluation of $H(|\psi_C\rangle; P)$ for CSS error-correcting code states, comparing Bravyi et al.'s Bivariate Bicycle (BB) qLDPC codes [3], namely $[[72,12,6]]$, $[[90,8,10]]$, $[[108,8,10]]$, Gross $[[144,12,12]]$, and Two-Gross $[[288,12,18]]$, together with four finite hypergraph-product instances, against open rotated 2D surface codes $[[d^2, 1, d]]$ and matched-grid 2D toric codes.

**Theorem 2 (2D Euclidean spectral fidelity decay and CSS/qLDPC preparation bounds).** Let $P \subset \mathbb{R}^2$ be a 2D unit-spacing grid. (i) Euclidean spectral fidelity law, coherent branch control, and catalysis. Let $T = \sum_{\mu=1}^{K} \alpha_{\mu} T_{\mu}$ be any $K$-branch coherent LCU superposition of placed tensors $T_{\mu} \in \bigotimes_{s \in P} \mathcal{H}_s$ with common local output spaces (internal ancilla dimensions may vary across branches), followed by any site-local linear map $A = \bigotimes_{s \in P} A_s$. This covers coherent branch-controlled unitaries $\mathcal{S}(U_1, \ldots, U_K) = \sum_{\mu=1}^{K} |\mu\rangle\langle\mu|_c \otimes U_{\mu}$ with control $c$ at any site $s_0 \in P$ or delocalized across $P$, since the placed Choi tensor embeds into a $K$-branch flagged direct sum and any localized control projection $\langle +|_c$ is absorbed into $A$ so that the target $Y$ is unflagged. Dropping zero-amplitude terms ($\alpha_{\mu} = 0$), let $K$ be the number of active

branches. Because $F(X,Y)$ in Eq. (1) is scale-invariant, normalization and any nonzero post-selection probability $p > 0$ cancel. For any target $Y$ locally unitarily equivalent to a product of shared labels on $P$,

$$F(AT,Y) \leq \sum_{\mu=1}^{K} 2^{-\frac{w(Y)-\mathcal{P}_2(T_\mu)}{\Delta(P)}} \leq K \cdot 2^{-\frac{w(Y)-max_\mu \mathcal{P}_2(T_\mu)}{\Delta(P)}}. \quad (7)$$

This bound forces exponential decay $K \cdot 2^{-\Theta(n)} \to 0$ whenever $w(Y) - max_\mu \mathcal{P}_2(T_\mu) = \Theta(n^{3/2})$ and $\log_2 K = o(n)$ (in particular, $K = \mathrm{poly}(n)$). By the additive measure $\overline{H}$ in Theorem 1(ii), Eq. (7) also holds under joint-fidelity catalysis $F(A(T \otimes C), Y \otimes C)$ for any finite-dimensional Bell/GHZ shared-label catalyst $C$ on $P$ returned intact, since $\overline{H}(C) = w(C)$ cancels. (ii) Pointwise planar-cut, CVZ, and non-planar circuit blindness on stride-$w$ routers. On $P = [0, L-1]^2$ with $n = L^2$, $L$ even, and $w = L/2$, every planar straight line $\ell(\theta, t)$ in $\mathbb{R}^2$ satisfies $max(\mathrm{rank}_\ell(|\mathcal{J}(U_H^{(w)})\rangle), \mathrm{rank}_\ell(|\mathcal{J}(U_V^{(w)})\rangle)) = \mathrm{rank}_\ell(|\mathcal{J}(V_\times^{(w)})\rangle)$, and likewise for $\mathrm{CNOT}_H, \mathrm{CNOT}_V, \mathrm{CNOT}_\times$. Every planar cut, planar Crofton rank integral, and vertex-additive CVZ functional is therefore vacuous on these flagged routers. The same holds for the unflagged equal-weight superposition $U_H + U_V$, whose single-site marginals satisfy $\rho_s = I_{r^2}/r^2$ identically, while non-planar checkerboard cuts saturate at depth $D = 1$. (iii) Exponential process-fidelity decay for 2D cross-quadrant routing. On $P = [0, L-1]^2$ with $\Delta(P) = 2(\sqrt{n} - 1)$, consider any $K$-branch post-selected coherent LCU of depth-$D$, range-$\xi$ adaptive 2D circuit branches, represented by fixed-trajectory Kraus superpositions $\sum_{\mu=1}^{K} \alpha_\mu K_{\mu,k_\mu}$. Any approximation to quadrant-crossing SWAP routing $V_\times^{(w)}$ at process fidelity $F_{\mathrm{ent}} > 0$ obeys

$$D\xi + \frac{2(\sqrt{n}-1)\log_2(K/F_{\mathrm{ent}})}{n\log_2 r} \geq \sqrt{2}w. \quad (8)$$

For Manhattan-budget branches satisfying $D\xi \leq w = \sqrt{n}/2$ on qubits with $r = 2$, process fidelity decays exponentially in $n$:

$$F_{\mathrm{ent}}\left(AU_{\mathrm{LCU}}, V_\times^{(L/2)}\right) \leq K \cdot 2^{-\frac{\sqrt{2}-1\, n^{3/2}}{4 \quad \sqrt{n}-1}} = K \cdot 2^{-\Theta(n)}, \quad (9)$$

certifying $F_{\mathrm{ent}} \leq 0.4325$ on $4 \times 4$ qubits ($n = 16, K = 2$), $F_{\mathrm{ent}} \leq 0.3358$ at $8 \times 8$ ($n = 64, K = n$), $F_{\mathrm{ent}} \leq 3.00 \times 10^{-11}$ at $20 \times 20$ ($n = 400, K = n$), and $F_{\mathrm{ent}} \leq 8.54 \times 10^{-27}$ at $30 \times 30$ ($n = 900, K = n$). Replacing each SWAP by a physical CNOT halves the exponent via Corollary 1, giving $F_{\mathrm{ent}}(AU_{\mathrm{LCU}}, \mathrm{CNOT}_\times) \leq K \cdot 2^{-(\frac{\sqrt{2}}{4}n^{3/2} - W_{\mathrm{tot}})/(2(\sqrt{n}-1))}$, which certifies $F_{\mathrm{ent}} \leq 2.47 \times 10^{-7}$ at $24 \times 24$ ($K = n$) against the Manhattan wire budget $W_{\mathrm{tot}} \leq \frac{1}{4}n^{3/2}$ (Fig. 2A). (iv) Adaptive-LCU preparation bound for CSS stabilizer subgroup states. For any CSS stabilizer code, define its embedded logical-zero $X$-stabilizer subgroup state

$$|\psi_C\rangle := |\overline{0}^{\otimes k}\rangle = \frac{1}{\sqrt{|C_X|}} \sum_{c \in C_X} |c\rangle, C_X = \mathrm{rowspan}_{\mathbb{F}_2}(H_X) \leq \mathbb{F}_2^n, \quad (10)$$

anchored at a coordinate placement $P \subset \mathbb{R}^2$. Theorem 1(iii) and Proposition A.5 of Ref. [35] evaluate the placement-dependent spectral weight $H(|\psi_C\rangle; P) = \mathcal{P}_2(|\psi_C\rangle; P)$ directly from $(H_X, H_Z)$ and $P$. Although $H(|\psi_C\rangle; P)$ for a single static state coincides with the Gaussian–Crofton entanglement integral, Corollary 1 and Eq. (3) show that this geometric obstruction survives mid-circuit measurement, adaptive feedforward, post-selection, and $K$-branch coherent LCU: any $K$-branch adaptive CNOT/CZ LCU circuit preparing $|\psi_C\rangle$ exactly or by algebraic degeneration ($\trianglelefteq_P$) obeys

$$W_{\text{tot}} + \Delta(P)\log_2 K \geq H(|\psi_C\rangle; P). \quad (11)$$

*Proof.* Parts (i)–(iii) follow from monotonicity, Eq. (3), Eq. (4), catalysis cancellation $\overline{H}(C) = w(C)$ via Corollary 8.4 of Ref. [35], the analytical $|\tan\theta| \gtrless 1$ dichotomy (Methods), and Corollary 1 with $w(|\mathcal{J}(V_\times^{(w)})\rangle) = \sqrt{2}wn\log_2 r$ and $w(|\mathcal{J}(\text{CNOT}_\times)\rangle) = \frac{\sqrt{2}}{4}n^{3/2}$. For (iv), $|\psi_C\rangle \trianglelefteq_P \sum_{\mu=1}^{K} \alpha_\mu T_\mu$ implies $H(|\psi_C\rangle) = \mathcal{P}_2(|\psi_C\rangle) \leq max_\mu \mathcal{P}_2(T_\mu) + \Delta(P)\log_2 K \leq W_{\text{tot}} + \Delta(P)\log_2 K$ via Axiom (A2), Eq. (3), and Corollary 1. Exact numerical values follow from evaluating Proposition A.5 of Ref. [35] over $\mathbb{F}_2$ (Methods).

**Benchmarks on BB and HGP qLDPC codes vs. local 2D codes.** To test concrete 2D hardware layouts without periodic wrap-around artifacts, we evaluated all five Bravyi et al. Bivariate Bicycle (BB) qLDPC codes [3] alongside matched-size 2D toric codes under two embeddings: a $2 \times 2$ *bilayer pillowcase-folded torus* $x_{\text{fold}}(i) = min(i, \ell - 1 - i), y_{\text{fold}}(j) = min(j, m - 1 - j)$ modeling a flip-chip processor where every periodic toric stabilizer has length at most $1$, and a strictly planar zero-overlap *single-layer* unit grid refined by simulated annealing (SA) minimizing total stabilizer convex-hull perimeter (Methods, Supplementary Information S2). We also benchmarked open rotated 2D surface codes $[[d^2, 1, d]]$ (Fig. 2B). *Local 2D topological codes:* Open rotated surface codes ($d \in \{3,5,\ldots,15\}$) obey the bulk law $H(|\psi_{\text{Surf},d}\rangle) = d(d-1) = n - \sqrt{n} < n$ ($H/n = 1 - 1/d \to 1$), and bilayer-folded 2D toric codes flatten to $O(1)$ ($H/n \in [0.546,0.697]$) across $n = 72 - 288$. *Bivariate Bicycle qLDPC codes:* Long-range cyclic shifts $x^3, y^2, y^7$ survive torus folding, consistent with 2D connectivity trade-offs [22, 24], yielding clear spectral excess over matched folded toric controls: $1.011$/q vs. $0.546$/q ($1.85\,\times$) for $[[72,12,6]]$; $1.923$/q vs. $0.620$/q ($3.10\,\times$) for $[[90,8,10]]$; $1.245$/q vs. $0.635$/q ($1.96\,\times$) for $[[108,8,10]]$; $H = 193.3$ ($1.342$/q, $2.16\,\times$) for Gross $[[144,12,12]]$; and $H = 583.8$ ($2.027$/q, $2.91\,\times$) for Two-Gross $[[288,12,18]]$. After SA refinement on the zero-overlap single-layer unit grid, the excess persists: $H_{\text{SA}} = 194.8$ ($2.706$/q) for $[[72,12,6]]$, $H_{\text{SA}} = 472.5$ ($3.281$/q, $1.48\,\times$ folded-1L toric and $3.28\,\times$ the open surface asymptote) for Gross $[[144,12,12]]$, and $H_{\text{SA}} = 1563.3$ ($5.428$/q, $2.25\,\times$ folded-1L toric and $5.43\,\times$ the open surface asymptote) for Two-Gross $[[288,12,18]]$ (Supplementary Information S2). *Finite HGP qLDPC instances:* Four instances $\text{HGP}(H_0, H_0)$ built from column-weight-3 LDPC matrices ($4 \times 6, 6 \times 8, 9 \times 12, 12 \times 16$), giving $[[52,10]]$, $[[100,4]]$, $[[225,9]]$, and $[[400,16]]$ on compact $\lceil\sqrt{n}\rceil \times \lceil\sqrt{n}\rceil$ grids after SA refinement, show a steady finite-size rise in $H(|\psi_{\text{HGP}}\rangle; P)/n$ from $1.379$/q ($n = 52$) to $2.747$/q ($n = 100$), $3.761$/q ($n = 225$), and $5.797$/q ($n = 400$, $H = 2319.0$), well above the $O(1)$ ceiling of local 2D codes (Fig. 2B).

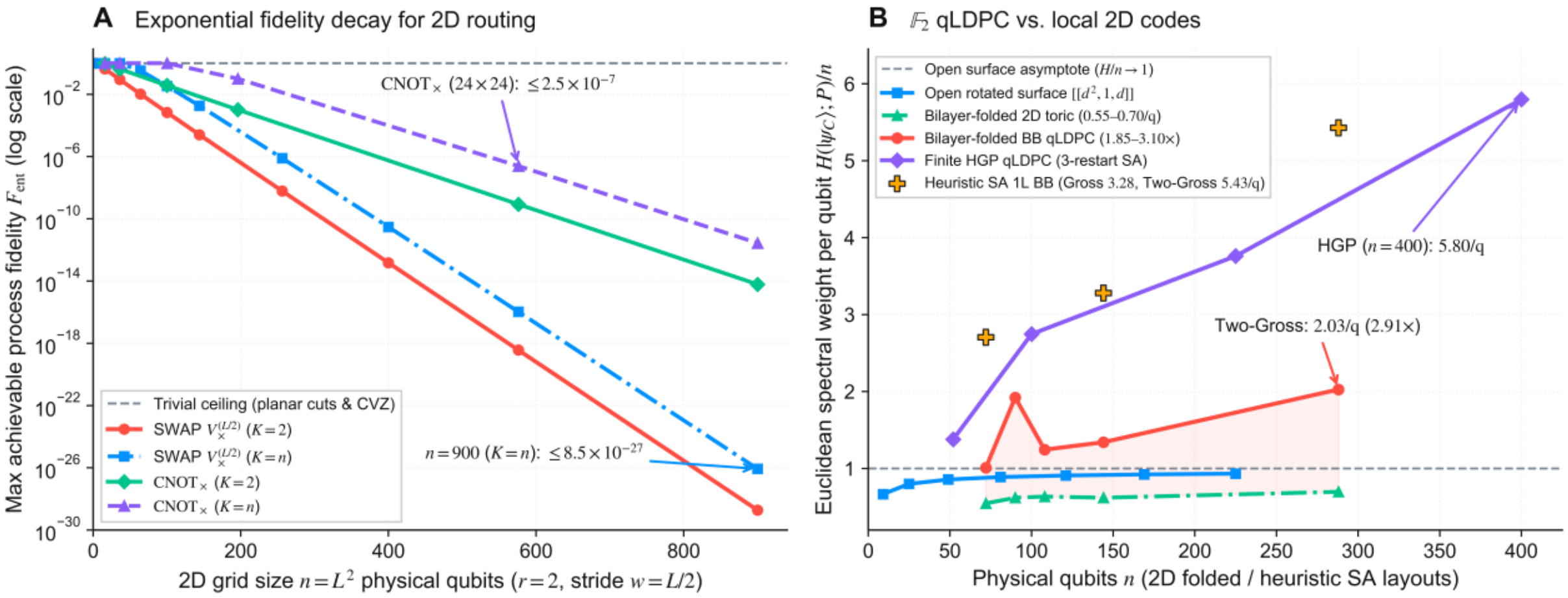

**Figure 2.** 2D exponential process-fidelity decay and parity-check CSS spectral weights (Theorem 2). (A) Log-scale maximum achievable entanglement, or process, fidelity $F_{\mathrm{ent}}$ versus 2D grid size $n = L^2$ for qubits ($r = 2$) under post-selected coherent branch-controlled LCU circuits, mid-circuit measurement, adaptive feedforward, and joint-fidelity Bell/GHZ catalysis. While every planar line cut, Crofton rank integration, and all CVZ functionals remain vacuous at $1.0$, $F_{\mathrm{ent}}$ decays exponentially to $0.432$ at $4 \times 4$ ($n = 16, K = 2$) and $8.5 \times 10^{-27}$ at $30 \times 30$ ($n = 900, K = n$) for $V_\times^{(L/2)}$, and to $2.5 \times 10^{-7}$ at $24 \times 24$ ($n = 576, K = n$) for physical transversal $\mathrm{CNOT}_\times$. (B) $\mathbb{F}_2$ parity-check evaluation via Theorem A.1 and Proposition A.5: open rotated 2D surface codes $[[d^2, 1, d]]$ obey $H = d(d - 1)$ with $H/n \to 1$, and bilayer-folded 2D toric codes flatten to $0.55 - 0.70$/qubit. By contrast, Bravyi et al.'s Bivariate Bicycle qLDPC codes exhibit $1.85 - 3.10 \times$ excess on bilayer-folded layouts, and remain at $3.28$/q for Gross and $5.43$/q for Two-Gross on SA-refined zero-overlap unit grids (gold crosses), while four increasing-size finite HGP qLDPC instances rise monotonically from $1.38$/q at $n = 52$ to $5.80$/q at $n = 400$ on SA-refined grids.

### Variational $\mathbb{R}^d$ fidelity principle and 3D icosahedral triple separation

For pure algebraic SLOCC and single-copy post-selected state conversion, the problem is permutation-invariant and independent of physical coordinates. Consequently, every placement $P \subset \mathbb{R}^d$ in every Euclidean dimension $d \geq 1$ yields a valid fidelity and asymptotic rate witness, giving the *variational* $\mathbb{R}^d$ *fidelity principle*:

$$F(AT_1, Y) \leq inf_{d \geq 1} inf_{\substack{P \subset \mathbb{R}^d \\ \Delta(P) > 0}} 2^{-\frac{w_P(Y) - \mathcal{P}_d(T_1)}{\Delta(P)}}, R_{\mathrm{SLOCC}}^{\mathrm{deg}}(T_1 \to Y) \leq inf_{d \geq 1} inf_{\substack{P \subset \mathbb{R}^d \\ \Delta(P) > 0}} \frac{\mathcal{P}_d(T_1)}{w_P(Y)}. \quad (12)$$

On four sites $\{1, 2, 3, 4\}$ with local qudit dimension $N \geq 2$, the three perfect matchings of $K_4$ define $|H^{(N)}\rangle := \langle N \rangle_{12} \otimes \langle N \rangle_{34}$, $|V^{(N)}\rangle := \langle N \rangle_{14} \otimes \langle N \rangle_{23}$, and $|\Phi_\times^{(N)}\rangle := \langle N \rangle_{13} \otimes \langle N \rangle_{24}$. On a bipartite lattice with conjugate $SU(N)$ representations $N \otimes \overline{N}$ [18]—or on $N$-level qudit registers matching nuclear-spin dimensions $N = 6,10$ in alkaline-earth optical lattices [5, 19]—the plaquette-RVB state is $|\psi_{\mathrm{RVB}}^{(N)}\rangle := |H^{(N)}\rangle + |V^{(N)}\rangle$, with tensor power $|\Psi_{\mathrm{PVBS},n}^{(N)}\rangle := |\psi_{\mathrm{RVB}}^{(N)}\rangle^{\otimes M}$.

**Theorem 3 (Variational $\mathbb{R}^d$ optimality of $P_{\mathrm{sq}}$, single-copy RVB fidelity, and 3D icosahedral triple separation).** (i) Global $\mathbb{R}^d$ optimality of the planar square for $K_4$. For any four-point embedding $P = \{p_1, p_2, p_3, p_4\} \subset \mathbb{R}^d$ in any dimension $d \geq 1$, Euler's quadrilateral identity and Schoenberg's $\mathbb{R}^d$ Ptolemy inequality analytically yield

$$L_X^2 \leq L_H^2 + L_V^2 \leq 2max(L_H, L_V)^2 \Longrightarrow inf_{d \geq 1} inf_{P \subset \mathbb{R}^d} \frac{max(L_H, L_V)}{L_X} = \frac{1}{\sqrt{2}}, \quad (13)$$

with equality if and only if $P$ is a planar square up to similarity. (ii) Single-copy fidelity ceiling and asymptotic bracket for bipartite-$SU(N)$ and $N$-qudit plaquette-RVB. For every $N \geq 2$, all 7 nontrivial bipartitions of $|\psi_{\mathrm{RVB}}^{(N)}\rangle$ of ranks $N, N^2, N(N+1)/2$, planar Crofton rank integration at $1.000$, and all vertex-additive CVZ functionals with $\rho_s = I_N/N$ give trivial rate bounds at least $1$. Under Eq. (12) on $P_{\mathrm{sq}}$, however, any single-copy post-selected SLOCC filter $A = A_1 \otimes A_2 \otimes A_3 \otimes A_4$ obeys

$$F\left(A \mid \psi_{\mathrm{RVB}}^{(N)}\rangle, |\Phi_{\times}^{(N)}\rangle\right) \leq 2N^{-(\sqrt{2}-1)} \approx 2N^{-0.4142}. \quad (14)$$

This ceiling drops below $1$ for all $N \geq 6$, giving $F \leq 0.9522$ at $N = 6$ and $F \leq 0.7706$ at $N = 10$. From below, it is bracketed by the explicit single-copy achievable fidelity $F_{\mathrm{ach}} \geq max(\frac{2}{N(N+1)}, \frac{4}{N^2} 1_{N \geq 4})$, obtained from an explicit rank-2 Pauli filter mapping $|\psi_{\mathrm{RVB}}^{(N)}\rangle \mapsto |\Phi_{\times}^{(2)}\rangle$ for all $N \geq 4$. This lower bound gives $F_{\mathrm{ach}} = 0.25$ at $N = 4$, $0.1111$ at $N = 6$, and $0.0400$ at $N = 10$ (Supplementary Information S1 and Fig. 3B). In the many-copy limit, this accompanies the two-sided asymptotic SLOCC bracket $\frac{1}{2}\frac{\log_2 \lfloor N/2 \rfloor}{\log_2 N} \leq R_{\mathrm{SLOCC}}(|\Psi_{\mathrm{PVBS},n}^{(N)}\rangle \rightarrow |\Phi_{\times,n}^{(N)}\rangle) \leq \frac{1}{\sqrt{2}} + \frac{1}{\sqrt{2}\log_2 N} \rightarrow [\frac{1}{2}, \frac{1}{\sqrt{2}}]$. (iii) 2D circular limit and 12-site 3D icosahedral triple separation. Regular $2m$-gons in $\mathbb{R}^2$ tighten the asymptotic ceiling monotonically as $\frac{1}{m\sin(\pi/(2m))} \rightarrow \frac{2}{\pi} \approx 0.6366$, with all $2^{2m-1} - 1$ bipartitions non-informative for $m \leq 5$ (Supplementary Information S2). In $\mathbb{R}^3$, consider the 12-site unit-circumradius regular icosahedron $P_{\mathrm{ico}}$ with $n = 12$ and $K = 16$ cap and equator matchings $|\Psi_{\mathrm{ico}}^{(N)}\rangle$ targeting the 6-diameter matching $|M_{\star}^{(N)}\rangle$, whose mean width is $\Delta(P_{\mathrm{ico}}) = \frac{15e_{\mathrm{ico}}}{\pi}(\pi - \arccos(-\sqrt{5}/3)) \approx 3.6635$. All CVZ functionals remain non-informative, and exhaustive enumeration of all $2^{11} - 1 = 2047$ arbitrary bipartitions yields $B_{\mathrm{bip}} = 4/6 = 2/3$. Linear-programming feasibility certification over all 2047 bipartitions further identifies all 168 linearly separable 3D hyperplane cuts of $P_{\mathrm{ico}}$, each of which is non-informative. By contrast, $P_{\mathrm{ico}}$ yields a triple separation and a single-copy fidelity ceiling below $1$ for all $N \geq 9$:

$$R_{\mathrm{SLOCC}}^{\mathrm{deg}} \overset{N \rightarrow \infty}{\rightarrow} 0.6048 < \frac{2}{\pi} \approx 0.6366 < B_{\mathrm{bip}} = \frac{2}{3} < 1, F\left(A \mid \Psi_{\mathrm{ico}}^{(N)}\rangle, |M_{\star}^{(N)}\rangle\right) \leq 16N^{-1.2946}, \quad (15)$$

giving $F \leq 0.8120$ at $N = 10$ (Fig. 3A).

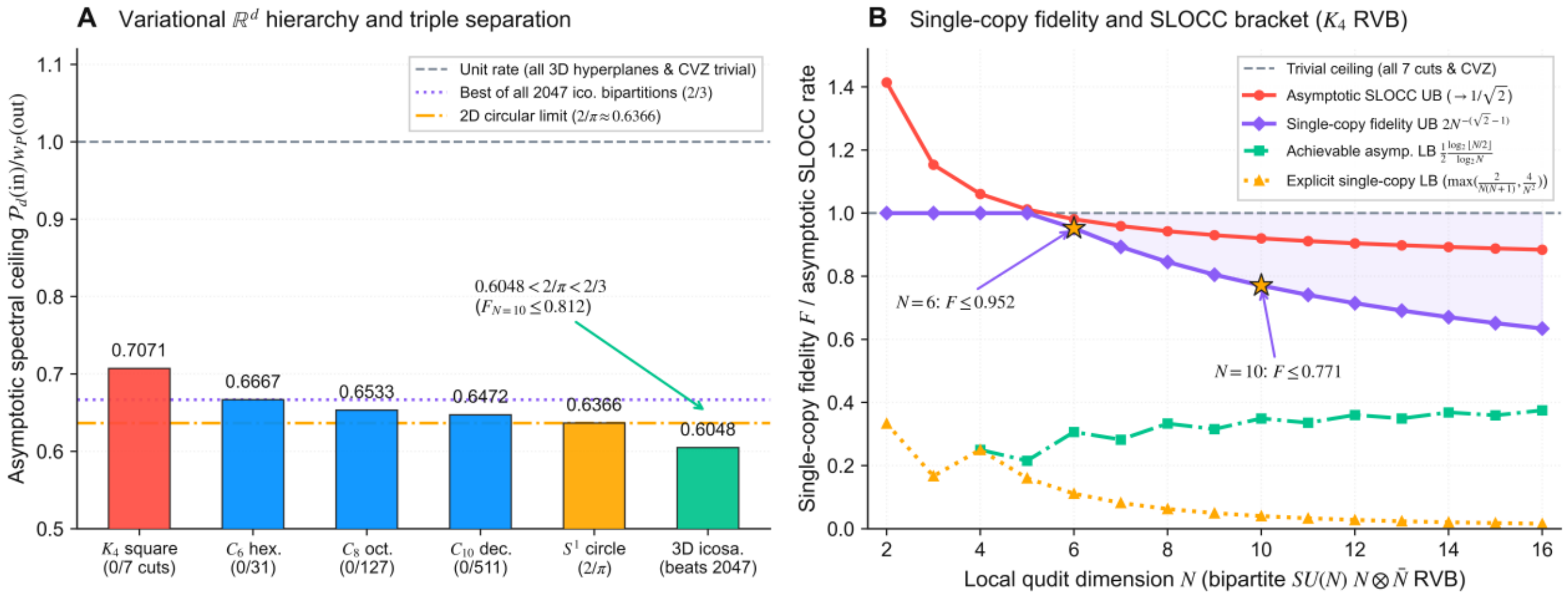

**Figure 3.** Variational $\mathbb{R}^d$ hierarchy, 3D icosahedral triple separation, and single-copy RVB fidelity ceilings (Theorem 3). (A) Asymptotic spectral ceilings across escalating variational embeddings: the planar square uniquely achieves $1/\sqrt{2}$ for $K_4$ over all $\mathbb{R}^d$ with 0/7 non-vacuous cuts, regular $2m$-gons descend toward $2/\pi \approx 0.6366$ with 0 non-vacuous cuts for $m \leq 5$, and the 3D regular icosahedron at $n = 12, K = 16$ achieves the triple separation $0.6048 < 2/\pi < 2/3$, beating all 2047 arbitrary bipartitions and certifying single-copy fidelity $F \leq 0.812$ at $N = 10$. (B) Single-copy post-selected SLOCC fidelity ceiling $F \leq 2N^{-(\sqrt{2}-1)}$ (purple diamonds), reaching $0.952 < 1$ at $N = 6$ and $0.771 < 1$ at $N = 10$, and explicit single-copy achievable fidelity lower bound $max(\frac{2}{N(N+1)}, \frac{4}{N^2} 1_{N \geq 4})$ (gold triangles), alongside the complete two-sided asymptotic SLOCC bracket for bipartite-$SU(N)$ and $N$-qudit plaquette-RVB states.

## Genuine multipartite ($|I| \geq 3$) convex-hull fidelity obstructions and 3D GHZ-web decay

A key advantage of Euclidean tensor geometry over edge-based invariants is that Axiom (A4) calibrates genuinely multipartite $k$-party GHZ states with $|I| = k \geq 3$ by the full convex-hull mean width $\Delta(I)$. Below we construct purely multipartite fidelity obstructions with zero two-body Bell pairs, both on single-copy states where all $2^{n-1} - 1$ bipartitions are non-informative and as an exponential state-fidelity decay law on 3D neutral-atom arrays.

**Theorem 4 (Genuine multipartite $|I| \geq 3$ fidelity obstructions and 3D pure-qubit GHZ-web decay).** (i) 2D regular-hexagon genuine 3-party GHZ with all $31/31$ bipartitions vacuous. On the unit regular hexagon $P_6 = \{0,1,2,3,4,5\} \subset \mathbb{R}^2$, let $|\Psi_{\text{arc}-3\text{GHZ}}^{(N)}\rangle := \sum_{k=0}^{2} \langle N \rangle_{\{k,k+1,k+2\}} \otimes \langle N \rangle_{\{k+3,k+4,k+5\}}$ target $|\Psi_{\triangle-3\text{GHZ}}^{(N)}\rangle := \langle N \rangle_{\{0,2,4\}} \otimes \langle N \rangle_{\{1,3,5\}}$. All 31 bipartitions and all CVZ functionals with $\rho_s = I_N/N$ are vacuous. Under Eq. (7), every single-copy SLOCC filter $A$ obeys

$$F\left(A|\Psi_{\text{arc}-3\text{GHZ}}^{(N)}\rangle, |\Psi_{\triangle-3\text{GHZ}}^{(N)}\rangle\right) \leq 3N^{-\frac{2\sqrt{3}-2}{3}} \approx 3N^{-0.4880}. \quad (16)$$

This ceiling is nontrivial below $1$ for all $N \geq 10$, giving $F \leq 0.9752 < 1$ at $N = 10$, above the explicit unfiltered $A = I$ single-copy baseline $F_{\text{ach}} = \frac{3}{N(N+2)}$ (Fig. 4A). It is accompanied by the two-sided asymptotic SLOCC bracket $\left[\frac{1}{2}\frac{\log_2 \lfloor N/2 \rfloor}{\log_2 N}, \frac{2+\sqrt{3}}{3\sqrt{3}} + \frac{\log_2 3}{\sqrt{3}\log_2 N}] \to [\frac{1}{2}, 0.7182\right]$. (ii) 3D unit-cube genuine 4-party GHZ with all $127/127$ bipartitions vacuous. On $P_{\text{cube}} = \{0,1\}^3 \subset \mathbb{R}^3$ with $\Delta(P_{\text{cube}}) = 3$, let $|\Psi_{\text{faces}}^{(N)}\rangle :=$ $|F_x^{(N)}\rangle + |F_y^{(N)}\rangle + |F_z^{(N)}\rangle$ superpose opposite-face 4-GHZ pairs of width $\Delta = 2$, targeting the inscribed regular tetrahedral pair $|\Psi_{\text{tet}}^{(N)}\rangle := \langle N\rangle_{T_{\text{even}}} \otimes \langle N\rangle_{T_{\text{odd}}}$ of width $\Delta(T_{\text{tet}}) = \frac{3\sqrt{2}}{\pi}\arccos(-1/3) \approx 2.5803$. All 127 bipartitions and all CVZ functionals are vacuous, yet

$$F\left(A \mid \Psi_{\text{faces}}^{(N)}\rangle, \mid \Psi_{\text{tet}}^{(N)}\rangle\right) \leq 3N^{-\frac{2\Delta(T_{\text{tet}})-4}{3}} \approx 3N^{-0.3868}. \quad (17)$$

This ceiling is nontrivial below $1$ for all $N \geq 18$, giving $F \leq 0.9807 < 1$ at $N = 18$, above the exact $A = I$ single-copy baseline $F_{\text{ach}} = \frac{3}{N(N+2)}$ (Fig. 4A), with a two-sided asymptotic SLOCC bracket converging to $\left[\frac{1}{3}, 0.7751\right]$. (iii) 3D macroscopic pure-qubit 4-GHZ-web exponential fidelity decay. Tile an $L \times L \times L$ 3D cubic lattice with $n = L^3$, $L$ even, $r = 2$, and $\Delta(P) = 3(n^{1/3} - 1)$ into $M = n/8$ stride-$w$ cubes of side $w = L/2$ carrying $|\Psi_{\text{tet-web},n}^{(2)}\rangle := \otimes_{i,j,k} |\Psi_{\text{tet},ijk}^{(2)}\rangle$. Every 3D hyperplane cut $h \subset \mathbb{R}^3$ and every CVZ functional are vacuous on the flagged face-branch superposition, as proved analytically in Methods via the minimum-normal-component dichotomy $\alpha(n) \in \text{argmin}_\alpha |n_\alpha|$, while non-planar cuts saturate at $D = 1$. Nevertheless, any $K$-branch face-budget coherent LCU satisfying $\mathcal{P}_3(T_\mu) \leq \frac{1}{2}wn$, followed by any site-local linear map $A = \otimes_{s \in P} A_s$, obeys

$$F\left(A \sum_{\mu=1}^{K} \alpha_\mu T_\mu, \mid \Psi_{\text{tet-web},n}^{(2)}\rangle\right) \leq K \cdot 2^{-\frac{\Delta(T_{\text{tet}})-2}{24}\frac{n^{4/3}}{n^{1/3}-1}} = K \cdot 2^{-\Theta(n)}, \quad (18)$$

certifying $F \leq 0.7179 < 1$ already on a $4 \times 4 \times 4$ array at $n = 64, K = 3$, $F \leq 0.0282$ at $8 \times 8 \times 8$ with $n = 512, K = n$, and $F \leq 3.29 \times 10^{-11}$ at $12 \times 12 \times 12$ with $n = 1728, K = n$ (Fig. 4B).

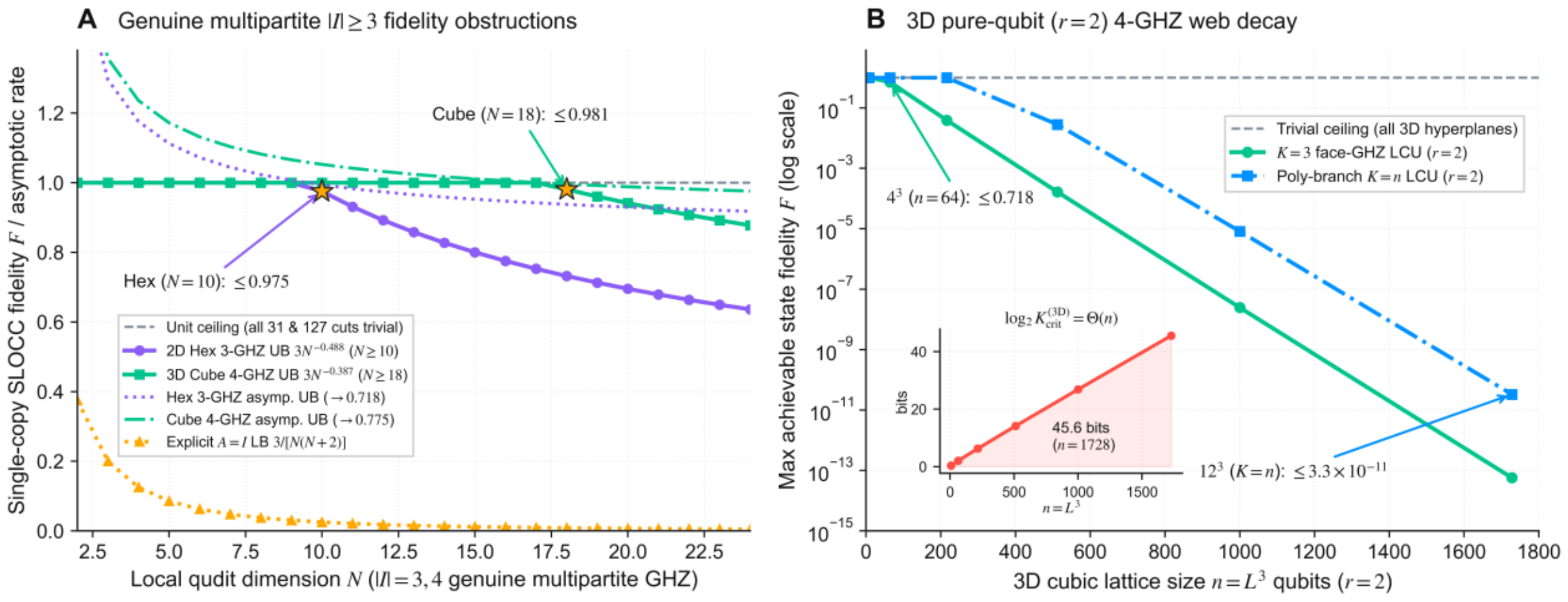

**Figure 4.** Genuine multipartite ($|I| \geq 3$) convex-hull fidelity obstructions and 3D pure-qubit 4-GHZ-web exponential decay (Theorem 4). (A) Single-copy post-selected SLOCC fidelity ceilings for 2D hexagon 3-GHZ, with $0/31$ cuts non-vacuous and $F \leq 3N^{-0.488}$ reaching $0.975 < 1$ at $N = 10$, and for 3D cube 4-GHZ, with $0/127$ cuts non-vacuous and $F \leq 3N^{-0.387}$ reaching $0.981 < 1$ at $N = 18$, alongside asymptotic SLOCC bounds and the explicit unfiltered $A = I$ single-copy lower bound $3/[N(N+2)]$. (B) Log-scale exponential state-fidelity decay on $L \times L \times L$ 3D neutral-atom arrays for $r = 2$: $F \leq 0.718$ already at $4 \times 4 \times 4$ ($n = 64, K = 3$), $F \leq 0.0282$ at $8 \times 8 \times 8$ ($n = 512, K = n$), and $F \leq 3.29 \times 10^{-11}$ at $12 \times 12 \times 12$ ($n = 1728, K = n$), governed by $\log_2 K_{\text{crit}}^{(3D)} = \Theta(n)$ (inset).

## Discussion

By pairing the correlation theorem (Theorem 8.3 and Corollary 8.4) and abelian-code Gaussian-cut formula (Theorem A.1 and Proposition A.5) of Ref. [35] with the Euclidean flat construction of Ref. [34], we obtained a quantitative fidelity law (Eq. (7)) and CSS preparation bound (Eq. (11)) covering post-selected adaptive circuits, coherent LCU superpositions, Bell/GHZ catalysis, BB and HGP qLDPC code states, and genuine multipartite entanglement ($|I| \geq 3$).

A central physical consequence is that coherent branch control and strict Bell/GHZ catalysis do not buy bulk spatial speedups. Superposing $K$ shallow circuit branches on a 2D or 3D processor adds at most the boundary term $\Delta(P)\log_2 K$, and a finite-dimensional Bell/GHZ catalyst returned intact in joint fidelity cancels out via the additive measure $\overline{H}$. The results also highlight how fixed-hardware circuit bounds diverge from permutation-invariant algebraic SLOCC: on a 2D grid, a factorized cat state $\otimes_j |H_j\rangle + \otimes_j |V_j\rangle$ can be bounded by a non-planar checkerboard bipartition in pure algebraic SLOCC, yet that cut saturates at depth $D = 1$ for local 2D or 3D gates. Conversely, our variational constructions—$K_4$ RVB, $2m$-gons for $m \leq 5$, the 12-site 3D icosahedron, 2D hexagon 3-GHZ, and 3D cube 4-GHZ—defeat all $2^{n-1} - 1$ bipartitions simultaneously.

Several boundaries of the current framework point directly to open problems. Equation (7) is informative when $\log_2 K \ll n$ (including polynomial-branch LCU and $O(1)$-branch superpositions), whereas exponentially branched dimer liquids with $\log_2 K \approx 0.42n$ exceed the bulk scale. Our catalysis bound (Eq. (20)) applies to joint-fidelity catalysis where a shared-label catalyst $C$ is returned unchanged in $F(A(T \otimes C), Y \otimes C)$; extending it to resource-consuming protocols where $C$ is measured or consumed, or to general entangled catalysts, remains open. Similarly, because Theorem 8.3 of Ref. [35] currently covers only shared-label targets, Theorem 2(iv) yields exact or degeneration preparation bounds for embedded logical-zero $X$-stabilizer states rather than finite-fidelity bounds for general CSS codes [22, 24].

Extending correlation-fidelity inequalities from shared-label products to general CSS stabilizer states—and to logical-subspace operations and syndrome-extraction circuits on reconfigurable 2D and 3D neutral-atom processors [1–3]—would connect arithmetic tensor geometry directly to fault-tolerant quantum computation. Specializing the two-error modular-Frobenius stability estimate of Ref. [35] (Theorem 8.1 at radix $D = 2$) to dyadic Clifford+$T$ circuits with bounded $T$-count [37] also offers a route to Euclidean speed limits under simultaneous Hilbert-space noise and $2^Q$-divisible arithmetic phase-overflow errors.

## Methods

### Mathematical framework and dependence on Refs. [34, 35]

Our spectral upper bounds and exponential fidelity ceilings (Theorems 2(i),(iii)–(iv), 3(ii)–(iii), and 4) rely on four results from OpenAI's 2026 preprints [34, 35]: (1) existence of compatible ordinary spectral functionals $H$ on every Euclidean $d$-flat satisfying Axiom Set $\mathcal{A}_P$ for arbitrary finite local dimensions $\mathcal{H}_s$ (Ref. [34], Theorem 1.1; Ref. [35], Theorem 5.8 and Corollary 5.9); (2) the flat-supremum sum rule $\mathcal{P}_d(\sum_{\mu=1}^{K} T_\mu) \leq \Delta(P)\log_2(\sum_{\mu=1}^{K} 2^{\mathcal{P}_d(T_\mu)/\Delta(P)})$ (Ref. [35], Eq. (16.2)); (3) the sharp correlation bound $\mathcal{P}_d(X) + \Delta(P)\log_2(\gamma^{-2}) \geq w(Y)$ over $\mathbb{C}$ and its tensor-product-additive averaged measure $\overline{H}(X) = \int H(X)d\mu(H)$ (Ref. [35], Theorem 8.3 and Corollary 8.4); and (4) the two-error modular-Frobenius stability estimate and exact Gaussian-cut evaluation for finite abelian subgroup codes (Ref. [35], Theorem 8.1 and Theorem A.1).

All remaining results hold *unconditionally* without invoking Refs. [34, 35]: the $n = 3$ Crofton-weighted CVZ realization of $\mathcal{A}_P$ and $n \geq 4$ vertex-additive CVZ no-go (Theorem 1(i)); the Choi–CNOT local-unitary equivalence $|\mathcal{J}(\mathrm{CNOT}_{xy})\rangle \cong \langle 2 \rangle_{\{x,y\}}$ and adaptive-feedforward trajectory reduction (Corollary 1); all pointwise planar line-cut, 3D hyperplane-cut, unflagged marginal-uniformity, non-planar circuit saturation, and exhaustive $2^{n-1} - 1$ bipartition proofs (Theorems 2(ii), 3, and 4); the global $\mathbb{R}^d$ Euler–Ptolemy optimality proof for $K_4$ (Theorem 3(i)); and all explicit achievable SLOCC and single-copy fidelity lower bounds (Theorems 3(ii) and 4(i)–(ii)).

## Adaptive feedforward, Choi–CNOT calibration, coherent branch control, and catalytic fidelity proofs

Fixed-trajectory reduction of non-local adaptive classical feedforward (Corollary 1). Consider an adaptive circuit $\mathcal{C}$ on $P \subset \mathbb{R}^d$ incorporating arbitrary in-chip ancillas, mid-circuit projective or POVM measurements $\left\{M_s^{(k_s)}\right\}$ at sites $s \in P$, and non-local classical feedforward controlling subsequent single-site unitaries $V_{s'}(k)$ at arbitrary distant sites $s' \in P$. Let $k = (k_1, k_2, \ldots) \in \mathcal{K}_{\mathrm{succ}}$ denote a successful, heralded complete measurement record occurring with strictly positive probability $p_k > 0$. Here $\mathcal{K}_{\mathrm{succ}}$ comprises all trajectories with $p_k > 0$ for deterministic circuits and the heralded success trajectories for post-selected protocols. Because $\mathcal{C}$ prepares a pure state $|\psi\rangle$ or implements a unitary $U$ on $k \in \mathcal{K}_{\mathrm{succ}}$, the post-selected Kraus operator $K_k$ satisfies $K_k|0\rangle^{\otimes n} = \sqrt{p_k}|\psi\rangle$ or $K_k = \sqrt{p_k}U$. Once $k$ is fixed, every classically conditioned feedforward gate $V_{s'}(k)$ reduces to a fixed single-site linear operator on $\mathcal{H}_{s'}$, and every measurement projector $M_s^{(k_s)}$ reduces to a fixed local linear operator at site $s$. Expanding each multi-site gate $g_m^{(k)} = \sum_{a=1}^{r_m^{(k)}} \bigotimes_{s \in S_m^{(k)}} L_{m,a}^{(s)}$ into its operator-Schmidt decomposition and contracting all chronological time-legs and in-chip ancillas locally within $\mathcal{H}_s^{\mathrm{out}} \otimes \mathcal{H}_s^{\mathrm{in}}$ yields the placed SLOCC restrictions $|\mathcal{J}(U)\rangle \propto | \mathcal{J}(K_k)\rangle \leq_P \bigotimes_{m=1}^{M_k} \langle r_m^{(k)} \rangle_{S_m^{(k)}}$ and $|\psi\rangle \leq_P |\mathcal{J}(U)\rangle$. Applying Lemma 1 and taking the minimum over all $k \in \mathcal{K}_{\mathrm{succ}}$ with $p_k > 0$ proves Eq. (6).

Exact local-unitary calibration of $\mathrm{CNOT}_{xy}$ and $\mathrm{SWAP}_{xy}$. On two qubits with $r = 2$ at sites $x, y \in P$, the unnormalized Choi vector of $\mathrm{CNOT}_{xy} = |0\rangle\langle 0|_x \otimes I_y + |1\rangle\langle 1|_x \otimes X_y$ is

$$|\mathcal{J}(\mathrm{CNOT}_{xy})\rangle = \sum_{a,b \in \{0,1\}} |a\rangle_{x,\mathrm{out}} |a\rangle_{x,\mathrm{in}} \otimes |b \oplus a\rangle_{y,\mathrm{out}} |b\rangle_{y,\mathrm{in}} = |00\rangle_x \otimes |\Phi^+\rangle_y + |11\rangle_x \otimes |\Psi^+\rangle_y, \tag{19}$$

where $|\Phi^+\rangle = |00\rangle + |11\rangle$ and $|\Psi^+\rangle = |10\rangle + |01\rangle$. Because $\{|00\rangle_x, |11\rangle_x\}$ are orthonormal on $\mathcal{H}_x^{\mathrm{out}} \otimes \mathcal{H}_x^{\mathrm{in}}$ and $\left\{\frac{1}{\sqrt{2}}|\Phi^+\rangle_y, \frac{1}{\sqrt{2}}|\Psi^+\rangle_y\right\}$ are orthonormal on $\mathcal{H}_y^{\mathrm{out}} \otimes \mathcal{H}_y^{\mathrm{in}}$, there exist local unitaries $W_x, W_y \in U(4)$ such that $|\mathcal{J}(\mathrm{CNOT}_{xy})\rangle = \sqrt{2}(W_x \otimes W_y)\langle 2 \rangle_{\{x,y\}}$. Since both $\mathcal{P}_d$ and the fidelity $F(X, Y)$ in Eq. (1) are strictly invariant under nonzero scalars and site-local unitaries, $\mathcal{P}_d(|\mathcal{J}(\mathrm{CNOT}_{xy})\rangle) = \|x - y\|_2$ identically, and Theorem 8.3 of Ref. [35] applies verbatim to any tensor product of disjoint CNOT gates such as $\mathrm{CNOT}_\times$. Likewise, $|\mathcal{J}(\mathrm{SWAP}_{xy})\rangle = \sum_{a,b=1}^{r} |b, a\rangle_x \otimes |a, b\rangle_y$ is locally unitarily equivalent to $\langle r^2 \rangle_{\{x,y\}}$ via index relabeling on site $y$, yielding $\mathcal{P}_d(|\mathcal{J}(\mathrm{SWAP}_{xy})\rangle) = 2\|x - y\|_2 \log_2 r$.

Coherent branch-controlled circuits and catalytic fidelity immunity (Theorem 2(i)). For any coherent linear combination $T = \sum_{\mu=1}^{K} \alpha_\mu T_\mu$ on $P$, drop any zero-coefficient terms so that the active index set $\mathcal{M} := \{\mu : \alpha_\mu \neq 0\}$ satisfies $|\mathcal{M}| \leq K$. Form the placed direct sum $\bigoplus_{\mu \in \mathcal{M}} T_\mu$ on the block-expanded local Hilbert spaces $\tilde{\mathcal{H}}_s := \bigoplus_{\mu \in \mathcal{M}} \mathcal{H}_s^{(\mu)}$ at every site $s \in P$, with canonical block-projection maps $\Pi_s^{(\mu)} : \tilde{\mathcal{H}}_s \to \mathcal{H}_s$. Fixing any single anchor site $s_0 \in P$, define $B_{s_0} := \sum_{\mu \in \mathcal{M}} \alpha_\mu \Pi_{s_0}^{(\mu)}$ to absorb all branch amplitudes $\alpha_\mu$ locally and set $B_s := \sum_{\mu \in \mathcal{M}} \Pi_s^{(\mu)}$ for all $s \neq s_0$. This yields the exact placed restriction $T = (\bigotimes_{s \in P} B_s)\left(\bigoplus_{\mu \in \mathcal{M}} T_\mu\right) \leq_P \bigoplus_{\mu \in \mathcal{M}} T_\mu$. Hence Axioms (A2) and (A3) give $\mathcal{P}_d(AT) \leq \mathcal{P}_d(\bigoplus_{\mu \in \mathcal{M}} T_\mu) \leq \Delta(P)\log_2(\sum_{\mu \in \mathcal{M}} 2^{\mathcal{P}_d(T_\mu)/\Delta(P)})$ for every site-local linear map $A = \bigotimes_{s \in P} A_s$. Likewise, for any coherent branch-controlled unitary $\mathcal{S}(U_1, \ldots, U_K) = \sum_{\mu=1}^{K} |\mu\rangle\langle\mu|_c \otimes U_\mu$, including instantiated fixed-circuit order superpositions, with control $c$ located at any site $s_0 \in P$ or delocalized across $P$ via a GHZ control $\sum_\mu |\mu\rangle\langle\mu|^{\otimes n} \otimes U_\mu$, the placed Choi tensor embeds as a restriction of the flagged direct sum $\bigoplus_{\mu=1}^{K} |\mathcal{J}(U_\mu)\rangle$. Specifically, applying local block-summing projections $B_s$ on all sites $s \neq s_0$ recovers the localized control at $s_0$, while retaining disjoint blocks at all $s \in P$ yields the delocalized control. Thus $\mathcal{P}_d(A|\mathcal{J}(\mathcal{S})\rangle) \leq \Delta(P)\log_2(\sum_{\mu=1}^{K} 2^{\mathcal{P}_d(|\mathcal{J}(U_\mu)\rangle)/\Delta(P)})$, immediately yielding Eq. (7). Projecting a localized control register onto $\langle +|_c$ to recover an unflagged target unitary is itself a site-local linear map absorbed into $A$, and because $F(X, Y)$ in Eq. (1) is strictly invariant under nonzero scalar rescaling, any nonzero post-selection success probability $p > 0$ cancels identically. Consider next an adaptive circuit, or the enlarged mathematical upper-bound model $\sum_{\mu=1}^{K} \alpha_\mu K_{\mu,k_\mu}$ combining fixed-trajectory heralded adaptive Kraus operators or local unitary branches without non-local coherent control, that discards the mid-circuit measurement record $k$ and outputs a mixed state $\rho = \sum_k p_k |\psi_k\rangle\langle\psi_k|$ or a CPTP channel $\mathcal{E}(\rho) = \sum_k K_k \rho K_k^\dagger$. By linearity of fidelity, $F(\rho, |\phi\rangle\langle\phi|) = \sum_k p_k F(|\psi_k\rangle, |\phi\rangle) \leq max_k F(|\psi_k\rangle, |\phi\rangle)$ for any pure shared-label target $Y = |\phi\rangle$. Similarly, trace preservation $\sum_k K_k^\dagger K_k = I$ gives $\sum_k \|K_k\|_F^2 / r^n = 1$, whence $F_{\text{ent}}(\mathcal{E}, V) = \sum_k \frac{\|K_k\|_F^2}{r^n} F(|\mathcal{J}(K_k)\rangle, |\mathcal{J}(V)\rangle) \leq max_k F(|\mathcal{J}(K_k)\rangle, |\mathcal{J}(V)\rangle)$ for any shared-label target unitary $V$, extending Eq. (7) directly to mixed-state and CPTP-channel adaptive outputs under worst-trajectory budgets. For catalytic preparation with any Bell/GHZ catalyst $C = \bigotimes_\alpha \langle r_\alpha \rangle_{I_\alpha}$ on $P$, the target $Y \otimes C$ remains a product of shared labels with exact spectral weight $w(Y \otimes C) = w(Y) + w(C)$. Applying the averaged functional $\overline{H}$ of Ref. [35], Corollary 8.4, which satisfies $\overline{H}(X \otimes C) = \overline{H}(X) + \overline{H}(C)$ and $\overline{H}(C) = w(C)$, gives

$$\overline{H}(T) + w(C) + \Delta(P)\log_2\left(\frac{1}{F(A(T \otimes C), Y \otimes C)}\right) \geq \overline{H}(A(T \otimes C)) + \Delta(P)\log_2\left(\frac{1}{F}\right) \geq w(Y) + w(C), \quad (20)$$

so $w(C)$ cancels identically and $\overline{H}(T) \leq \mathcal{P}_d(T)$ recovers Eq. (7) unchanged.

## Pointwise cut blindness, marginal uniformity, and non-planar circuit saturation

Planar line-cut dichotomy on stride-$w$ grids. Every stride-$w$ square $Q_{ij}^{(w)} = \{1_{ij}, 2_{ij}, 3_{ij}, 4_{ij}\}$ is a rigid translate of $[0, w]^2$. Consider any straight line $\ell(\theta, t) = \{(x, y) \in \mathbb{R}^2 : x\cos\theta + y\sin\theta = t\}$ avoiding grid vertices. If $|\tan\theta| < 1$, equivalently $|\cos\theta| > |\sin\theta|$, the projections along the normal $(\cos\theta, \sin\theta)$ satisfy $|(p_2 - p_1) \cdot n| > |(p_4 - p_1) \cdot n|$, which makes a vertical $\{1_{ij}, 4_{ij}\} : \{2_{ij}, 3_{ij}\}$ split geometrically impossible on every translate $Q_{ij}^{(w)}$. Consequently, every $2:2$-split square is split horizontally into $\{1_{ij}, 2_{ij}\}:\{3_{ij}, 4_{ij}\}$, where $U_V^{(w)}$ and $V_\times^{(w)}$ both cross twice, while every $1:3$-split square is crossed once by both $U_V^{(w)}$ and $V_\times^{(w)}$. It follows that $\mathrm{rank}_\ell(|\mathcal{J}(U_V^{(w)})\rangle) = \mathrm{rank}_\ell(|\mathcal{J}(V_\times^{(w)})\rangle)$ identically across the entire grid. Symmetrically, $|\tan\theta| > 1$ implies $\mathrm{rank}_\ell(|\mathcal{J}(U_H^{(w)})\rangle) = \mathrm{rank}_\ell(|\mathcal{J}(V_\times^{(w)})\rangle)$. The exact same combinatorics holds for $\mathrm{CNOT}_H, \mathrm{CNOT}_V, \mathrm{CNOT}_\times$, proving Theorem 2(ii).

3D hyperplane-cut dichotomy on stride-$w$ cubic grids (Theorem 4(iii)). Consider any 3D hyperplane $h = \{x \in \mathbb{R}^3 : n \cdot x = t\}$ avoiding grid vertices, with nonzero normal $n = (n_x, n_y, n_z)$. By cube reflection and axis-permutation symmetry, assume without loss of generality that $n_x \geq n_y \geq n_z \geq 0$, and select the opposite-face branch $F_z$ corresponding to the smallest normal component $\alpha(n) \in \mathrm{argmin}_{\alpha \in \{x,y,z\}} |n_\alpha|$. On any stride-$w$ cube translate $C_{ijk}^{(w)} = p_0 + [0, w]^3$, rescaled to $[0,1]^3$, a 4-GHZ hyperedge contributes $1$ bit to $\log_2 \mathrm{rank}_h$ if and only if $h$ separates its vertices nontrivially. If $h$ leaves the face $\{z = 0\}$ strictly in $\{n \cdot x < t\}$, then $t > max_{\{z=0\}} n \cdot x = n_x + n_y$. Since $n_z \leq n_y \leq n_x$, the three vertices $(0,0,1), (0,1,1), (1,0,1)$ of $\{z = 1\}$ all satisfy $n \cdot v \leq n_x + n_y < t$, so at most the single vertex $(1,1,1)$ can lie in $\{n \cdot x > t\}$. Thus $C_{ijk}^{(w)}$ is split at most $1:7$, yielding $\log_2 \mathrm{rank}_h(F_z|_C) = \log_2 \mathrm{rank}_h(T|_C) \in \{0,1\}$. Symmetrically, if $\{z = 1\} \subset \{n \cdot x > t\}$, then $t < n_z$, so at most $(0,0,0)$ lies in $\{n \cdot x < t\}$, again giving $\log_2 \mathrm{rank}_h(F_z|_C) = \log_2 \mathrm{rank}_h(T|_C) \in \{0,1\}$. If instead $\{z = 0\} \subset \{n \cdot x > t\}$ or $\{z = 1\} \subset \{n \cdot x < t\}$, then $C_{ijk}^{(w)}$ is entirely uncut, giving $0 = 0$. In all remaining cases, $h$ cuts *both* faces $\{z = 0\}$ and $\{z = 1\}$, giving $\log_2 \mathrm{rank}_h(F_z|_C) = 2 \geq \log_2 \mathrm{rank}_h(T|_C)$. Summing across all $M = n/8$ translates proves analytically that $max_{\alpha \in \{x,y,z\}} \mathrm{rank}_h(\otimes\, C_\alpha) \geq \mathrm{rank}_h(|\Psi_{\mathrm{tet-web},n}^{(2)}\rangle)$ for every 3D hyperplane $h \subset \mathbb{R}^3$ and every even $L \geq 2$.

Unflagged marginal uniformity and depth-1 non-planar saturation. For the unflagged equal-weight superposition $|\Psi_+\rangle := |\mathcal{J}(U_H^{(w)})\rangle + |\mathcal{J}(U_V^{(w)})\rangle$ on $Q_{ij}^{(w)}$, tracing out any three sites yields four terms: two diagonal terms $\mathrm{Tr}_{\overline{s}}(|H\rangle\langle H|) = \mathrm{Tr}_{\overline{s}}(|V\rangle\langle V|) = r^6 I_{r^2}$ and two cross terms $\mathrm{Tr}_{\overline{s}}(|H\rangle\langle V|) = \mathrm{Tr}_{\overline{s}}(|V\rangle\langle H|) = r^2 I_{r^2}$, because contracting along the 4-cycle $1 - 2 - 3 - 4 - 1$ pairs input and output legs into a single trace loop proportional to $I_{r^2}$. Thus $\rho_s = I_{r^2}/r^2$ identically at every site $s \in P$, making every vertex-additive CVZ functional vacuous at least $1$. Meanwhile, any non-planar checkerboard bipartition $A:\overline{A}$ of an $L \times L$ grid has $\Theta(n)$ nearest-neighbor boundary edges. A single layer at $D = 1$ of nearest-neighbor SWAP gates across $A:\overline{A}$ therefore achieves cut rank $r^{\Theta(n)}$, matching or exceeding $V_\times^{(L/2)}$ and $\mathrm{CNOT}_\times$ across that cut at depth $D = 1$.

## Variational $\mathbb{R}^d$ geometry: Euler–Ptolemy optimality and 3D icosahedral construction

Global $\mathbb{R}^d$ optimality of the planar square for $K_4$ (Theorem 3(i)). Let $P = \{p_1, p_2, p_3, p_4\} \subset \mathbb{R}^d$ be any four points in any Euclidean dimension $d \geq 1$, with side lengths $a = \|p_1 - p_2\|, b = \|p_2 - p_3\|, c = \|p_3 - p_4\|, d' = \|p_4 - p_1\|$ and diagonals $e = \|p_1 - p_3\|, f = \|p_2 - p_4\|$. Writing $m_{13} = \frac{1}{2}(p_1 + p_3)$ and $m_{24} = \frac{1}{2}(p_2 + p_4)$, expanding $\|p_i - p_j\|^2$ in $\mathbb{R}^d$ yields Euler's quadrilateral identity:

$$e^2 + f^2 = a^2 + b^2 + c^2 + (d')^2 - 4\|m_{13} - m_{24}\|^2 \leq a^2 + b^2 + c^2 + (d')^2, \tag{21}$$

with equality if and only if $m_{13} = m_{24}$, i.e., a planar parallelogram. Independently, Schoenberg's $\mathbb{R}^d$ Ptolemy inequality, proved by inversion centered at $p_4$ in $\mathbb{R}^d$ followed by the Euclidean triangle inequality, gives $ef \leq ac + bd'$, with equality if and only if $p_1, p_2, p_3, p_4$ are coplanar and concyclic in cyclic order. Combining both inequalities gives $(e + f)^2 \leq (a + c)^2 + (b + d')^2 \leq 2max(a + c, b + d')^2$, with equality if and only if $P$ is a concyclic parallelogram with $a + c = b + d'$, i.e., a planar square up to similarity.

Regular $2m$-gons and 3D regular icosahedron (Theorem 3(iii)). On the unit regular $2m$-gon $P_{2m} \subset \mathbb{R}^2$, the $m$ antipodal diameters have total length $L_\star = 2m$, the mean width is $\Delta(P_{2m}) = 2m\sin(\pi/(2m))$, and each reflection matching $M_k$ pairs vertices symmetrically across a bisector with total chord length $L_M = 2\sum_{j=1}^{m} \sin\frac{(2j-1)\pi}{2m} = 2/\sin(\pi/(2m))$, giving $L_M/L_\star = \frac{1}{m\sin(\pi/(2m))} \rightarrow \frac{2}{\pi}$. In $\mathbb{R}^3$, the unit-circumradius regular icosahedron $P_{\text{ico}}$ has $12$ vertices given by $(\pm 1, \pm\varphi, 0)/\sqrt{1 + \varphi^2}$ and its cyclic permutations with $\varphi = \frac{1+\sqrt{5}}{2}$, $30$ edges of length $e_{\text{ico}} = 2/\sqrt{1 + \varphi^2} \approx 1.0515$, dihedral angle $\theta_{\text{ico}} = \arccos(-\sqrt{5}/3)$, and exact 3D mean width

$$\Delta(P_{\text{ico}}) = \frac{1}{2\pi}\sum_{e=1}^{30} e_{\text{ico}}\,(\pi - \theta_{\text{ico}}) = \frac{15e_{\text{ico}}}{\pi}(\pi - \arccos(-\sqrt{5}/3)) \approx 3.6635. \quad (22)$$

Each of the $6$ vertex-cap matchings pairs one antipodal diameter of length $2$ with $5$ edges linking the two opposing pentagonal caps, giving total length $2 + 5e_{\text{ico}} \approx 7.2573$. Each of the $10$ face-equator matchings pairs opposite triangular hemispheres along $6$ equatorial edges of total length $6e_{\text{ico}} \approx 6.3088 < 7.2573$. Against the $6$-diameter target of total length $L_\star = 12$, the maximum branch ratio is $(2 + 5e_{\text{ico}})/12 = \frac{1}{6} + \frac{5}{6\sqrt{1+\varphi^2}} \approx 0.6048$, and the single-copy fidelity exponent in Eq. (7) is $(12 - 7.2573)/\Delta(P_{\text{ico}}) \approx 1.2946$.

## Genuine multipartite $|I| \geq 3$ convex-hull widths and projection–star-fusion protocols

Exact 2D and 3D convex-hull mean widths (Theorem 4). On the unit regular hexagon $P_6 \subset \mathbb{R}^2$ with $\Delta(P_6) = 3$, each contiguous $3$-vertex arc $\{k, k + 1, k + 2\}$ forms an isosceles triangle of side lengths $1,1,\sqrt{3}$ with $\Delta = \frac{2+\sqrt{3}}{2}$, so each branch of $|\,\Psi_{\text{arc}-3\text{GHZ}}^{(N)}\rangle$ has weight $(2 + \sqrt{3})\log_2 N$. Each inscribed equilateral triangle $\{0, 2, 4\}$ or $\{1, 3, 5\}$ has side $\sqrt{3}$ and $\Delta = \frac{3\sqrt{3}}{2}$, giving target weight $3\sqrt{3}\log_2 N$ and single-copy fidelity exponent $(3\sqrt{3} - 2 - \sqrt{3})/3 = \frac{2\sqrt{3}-2}{3} \approx 0.4880$. On the 3D unit cube $P_{\text{cube}} = \{0,1\}^3 \subset \mathbb{R}^3$ with $\Delta(P_{\text{cube}}) = 3$, each square face $F_\alpha$ has $\Delta(F_\alpha) = 2$ and branch weight $4\log_2 N$, while each inscribed regular tetrahedron $T_{\text{even}}, T_{\text{odd}}$ has $6$ edges of length $\sqrt{2}$ and dihedral angle $\arccos(1/3)$, yielding

$$\Delta(T_{\text{tet}}) = \frac{1}{2\pi} \cdot 6\sqrt{2}(\pi - \arccos(1/3)) = \frac{3\sqrt{2}}{\pi}\arccos(-1/3) \approx 2.5803, \quad (23)$$

target weight $2\Delta(T_{\text{tet}})\log_2 N$, and single-copy fidelity exponent $(2\Delta(T_{\text{tet}}) - 4)/3 \approx 0.3868$. Explicit single-site projection, Fourier-basis measurement, and local star-fusion operators proving the unconditional lower bounds $\frac{1}{2}\frac{\log_2\lfloor N/2\rfloor}{\log_2 N}$ and $\frac{1}{3}\frac{\log_2\lfloor N/2\rfloor}{\log_2 N}$ for all $N \geq 3$ are detailed in Supplementary Information S1.

## Computational methods

Numerical computations were performed in IEEE-754 double precision in Python (SVD rank cutoff $10^{-10}$): 1. $\mathbb{F}_2$ CSS benchmarks and SA layouts (Theorem 2(iv)): Our $\mathbb{F}_2$ parity-check script constructed $H_X = [A \mid B]$ and $H_Z = [B^T \mid A^T]$ for all five Bravyi et al. BB qLDPC codes [3], matched-grid 2D toric codes with $A = 1 + x^{-1}$ and $B = 1 + y^{-1}$, open rotated 2D surface codes $[[d^2, 1, d]]$ for $d = 3 - 15$, and four finite-size column-weight-3 hypergraph-product qLDPC instances at $n = 52,100,225,400$. The script verified $H_X H_Z^T = 0 \bmod 2$ and $k = n - \mathrm{rank}_{\mathbb{F}_2}(H_X) - \mathrm{rank}_{\mathbb{F}_2}(H_Z)$, and ran 3-restart 2D simulated-annealing swap checks using exponential cooling $T_0 = 4.0 \rightarrow T_1 = 0.02$. Specifically, we ran 10,000 steps from the pillowcase-folded single-layer grid for BB codes with seeds 2026–2028, and 8,000 steps from the compact $\lceil\sqrt{n}\rceil \times \lceil\sqrt{n}\rceil$ grid for HGP instances, minimizing total stabilizer convex-hull perimeter as a heuristic wire-cost proxy rather than $H$ directly. Finally, we evaluated $H(|\psi_C\rangle; P) = \pi \mathbb{E}_{\theta \sim [0,2\pi)} \sum_j a_j(u_\theta) \langle u_\theta, x_j \rangle$, which is the 2D form of Proposition A.5 of Ref. [35], via $\mathbb{F}_2$ bitmask column-basis elimination over 360 and 720 uniform angles, achieving relative quadrature convergence $\leq 3.2 \times 10^{-6}$. 2. Variational $\mathbb{R}^d$ geometry and exhaustive bipartition checks (Theorem 3): Brute-force enumeration checked all $2^{2m-1} - 1$ bipartitions of $P_{2m}$ for $m \leq 6$ and all $2^{11} - 1 = 2047$ arbitrary bipartitions of $P_{\mathrm{ico}}$, together with linear-programming feasibility certification identifying all 168 linearly separable 3D hyperplane cuts of $P_{\mathrm{ico}}$, confirming $B_{\mathrm{bip}} = 2/3$ and 0/168 hyperplane violations. 3. Multipartite $|I| \geq 3$ bipartition checks (Theorem 4): Exhaustive combinatorial enumeration and full state-vector SVD for $N = 2,3$, up to $3^8 = 6561$ amplitudes, confirmed 0/31 informative bipartitions for the 2D hexagon 3-GHZ and 0/127 for the 3D cube 4-GHZ.

## Acknowledgments

Large language model assistants were used during manuscript preparation for exploratory algebraic checks, assistance in verifying derivations, verification scripting, and English language polishing. All concepts, proofs, data analyses, and conclusions were verified by the author, who takes full responsibility for the work.

## Supplementary Information

### S1. Explicit local projection, Bell-swapping, and multipartite star-fusion maps

Bipartite-$SU(N)$ and $N$-qudit plaquette-RVB lower bounds (Theorem 3(ii)). For the asymptotic rate at $N \geq 3$, partition $\{1, \ldots, N\} = S_1 \sqcup S_2$ with $|S_1| = m = \lfloor N/2 \rfloor$ and $|S_2| = \lceil N/2 \rceil \geq m$. Applying $\Pi_H = \Pi_{S_1}^{(1)} \otimes \Pi_{S_1}^{(2)} \otimes \Pi_{S_2}^{(3)} \otimes \Pi_{S_2}^{(4)}$ annihilates $|V^{(N)}\rangle$ identically and truncates to $\langle m \rangle_{12} \otimes \langle m \rangle_{34}$. Symmetrically, $\Pi_V$ isolates $\langle m \rangle_{14} \otimes \langle m \rangle_{23}$. Contracting 2 horizontal and 2 vertical copies via local Bell projections yields $|\Phi_\times^{(m)}\rangle^{\otimes 2} \leq_{P_{\mathrm{sq}}} |\psi_{\mathrm{RVB}}^{(N)}\rangle^{\otimes 4}$, giving rate $\frac{1}{2} \frac{\log_2 m}{\log_2 N}$. For the *single-copy* achievable fidelity lower bound, the unfiltered map $A = I$ gives $F(|\psi_{\mathrm{RVB}}^{(N)}\rangle, |\Phi_\times^{(N)}\rangle) = \frac{(2N)^2}{(2N^2+2N)N^2} = \frac{2}{N(N+1)}$ for all $N \geq 2$. Moreover, for all $N \geq 4$, the rank-2 Pauli local filter $A_1 = [Z \mid -ZX], A_2 = [Z \mid 0], A_3 = [X \mid I_2], A_4 = [0 \mid I_2]$, acting on the first four basis states and padded with zeros, satisfies $A_1 A_2^T = I_2, A_3 A_4^T = I_2, A_1 A_4^T = -ZX, A_2 A_3^T = ZX$. This maps $|\psi_{\mathrm{RVB}}^{(N)}\rangle \mapsto |\Phi_\times^{(2)}\rangle = \langle 2 \rangle_{13} \otimes \langle 2 \rangle_{24}$ identically and achieves $F_{\mathrm{ach}} = 4/N^2$.

Multipartite GHZ projection, star-fusion, and single-copy baselines (Theorem 4(i)–(ii)). On $P_6$ for $N \geq 3$, $\Pi_0 := \Pi_{S_1}^{\otimes\{0,1,2\}} \otimes \Pi_{S_2}^{\otimes\{3,4,5\}}$ isolates $\langle m \rangle_{012} \otimes \langle m \rangle_{345}$. Projecting sites 1,4 onto $\langle +|_m$ yields $\langle m \rangle_{02} \otimes$ $\langle m \rangle_{35}$, and local fusion $\sum_a |a\rangle\langle a, a|$ across two rotated copies yields $|\Psi_{\triangle-3\mathrm{GHZ}}^{(m)}\rangle \leq_{P_6} |\Psi_{\mathrm{arc}-3\mathrm{GHZ}}^{(N)}\rangle^{\otimes 2}$ at rate $\frac{1}{2}\frac{\log_2 m}{\log_2 N}$. On $P_{\mathrm{cube}}$, $\Pi_x := \Pi_{S_1}^{\otimes\{x=0\}} \otimes \Pi_{S_2}^{\otimes\{x=1\}}$ isolates $\langle m \rangle_{\{x=0\}} \otimes \langle m \rangle_{\{x=1\}}$. Projecting two diagonal vertices per face across $x, y, z$ copies creates two disjoint 3-edge spanning stars on $T_{\mathrm{even}}$ and $T_{\mathrm{odd}}$, which fuse locally via $\sum_a |a\rangle\langle a, a, a|$ into $|\Psi_{\mathrm{tet}}^{(m)}\rangle \leq_{P_{\mathrm{cube}}} |\Psi_{\mathrm{faces}}^{(N)}\rangle^{\otimes 3}$ at rate $\frac{1}{3}\frac{\log_2 m}{\log_2 N}$. For both single-copy benchmarks, the unfiltered map $A = I$ satisfies $\|\Psi\|^2 = 3N(N+2)$ and $\langle \Psi, \Psi_{\mathrm{target}} \rangle = 3N$, giving the exact achievable single-copy baseline $F_{\mathrm{ach}} = \frac{3}{N(N+2)}$ for all $N \geq 2$.

## S2. Numerical fidelity and spectral benchmarks

(1) 2D Quadrant-crossing SWAP $V_\times^{(L/2)}$ for $r = 2$: For $K = 2$, the process-fidelity ceiling decays as $F_{\mathrm{ent}} \leq 0.4325$ at $n = 16$, $9.00 \times 10^{-2}$ at $n = 36$, $1.05 \times 10^{-2}$ at $n = 64$, $1.50 \times 10^{-13}$ at $n = 400$, and $1.90 \times 10^{-29}$ at $n = 900$. For $K = n$, the ceiling decays as $F_{\mathrm{ent}} \leq 0.3358$ at $n = 64$, $3.00 \times 10^{-11}$ at $n = 400$, and $8.54 \times 10^{-27}$ at $n = 900$. The critical branch barrier grows as $\log_2 K_{\mathrm{crit}} = 2.21$ at $n = 16$, $7.57$ at $n = 64$, $43.60$ at $n = 400$, and $96.41$ at $n = 900$. (2) $\mathbb{F}_2$ CSS spectral weights and folded-torus control for real BB qLDPC vs. toric and rotated surface codes (Theorem 2(iv)): Open rotated 2D surface codes $[[d^2, 1, d]]$ yield $H(|\psi_{\mathrm{Surf},d}\rangle) = d(d-1) = 6.00$ at $d = 3, n = 9$, $20.00$ at $d = 5, n = 25$, $42.00$ at $d = 7, n = 49$, $72.00$ at $d = 9, n = 81$, $110.00$ at $d = 11, n = 121$, $156.00$ or $0.923$/q at $d = 13, n = 169$, and $210.00$ or $0.933$/q at $d = 15, n = 225$. Under the bilayer pillowcase-folded torus embedding $x_{\mathrm{fold}}(i) = min(i, \ell - 1 - i), y_{\mathrm{fold}}(j) = min(j, m - 1 - j)$ with zero wrap-around artifact, $[[72,12,6]]$ gives $H_{\mathrm{BB}} = 72.8$, or $1.011$/q, vs. $H_{\mathrm{Toric}} = 39.3$, or $0.546$/q, a $1.85 \times$ ratio. Likewise, $[[90,8,10]]$ gives $173.1$ ($1.923$/q) vs. $55.8$ ($0.620$/q), a $3.10 \times$ ratio, and $[[108,8,10]]$ gives $134.5$ ($1.245$/q) vs. $68.6$ ($0.635$/q), a $1.96 \times$ ratio. For the two largest codes, Gross $[[144,12,12]]$ gives $193.3$ ($1.342$/q) vs. $89.3$ ($0.620$/q), a $2.16 \times$ ratio, and Two-Gross $[[288,12,18]]$ gives $583.8$ ($2.027$/q) vs. $200.7$ ($0.697$/q), a $2.91 \times$ ratio. On the single-layer bijective pillowcase-folded unit grid with zero overlapping qubits, Gross $[[144,12,12]]$ yields $568.25$, or $3.946$/q, vs. Toric $318.40$, or $2.211$/q, a $1.78 \times$ ratio, while Two-Gross $[[288,12,18]]$ yields $1956.04$, or $6.792$/q, vs. Toric $695.83$, or $2.416$/q, a $2.81 \times$ ratio. After 3-restart 10,000-step 2D heuristic SA layout checks on the single-layer unit grid, reporting the best stabilizer-perimeter seed followed by all three seeds, $[[72,12,6]]$ yields $H_{\mathrm{SA}} = 194.82$, or $2.706$/q, with seeds $2.706,2.714,2.715$. Gross $[[144,12,12]]$ yields $472.46$, or $3.281$ /q, with seeds $3.281,3.338,3.277$, and Two-Gross $[[288,12,18]]$ yields $1563.25$, or $5.428$ /q, with seeds $5.453,5.476,5.428$. For the four finite-size HGP qLDPC instances on compact $\lceil\sqrt{n}\rceil \times \lceil\sqrt{n}\rceil$ 2D unit grids after 3-restart 8,000-step heuristic SA, $\mathrm{HGP}(4 \times 6)$ $[[52,10]]$ gives $H_{\mathrm{SA}} = 71.68$, or $1.379$/q, at $\Delta = 12.56$ with seeds $1.371,1.399,1.379$. $\mathrm{HGP}(6 \times 8)$ $[[100,4]]$ gives $274.66$, or $2.747$/q, at $\Delta = 18.00$ with seeds $2.747,2.684,2.822$. $\mathrm{HGP}(9 \times 12)$ $[[225,9]]$ gives $846.22$, or $3.761$/q, at $\Delta = 28.00$ with seeds $3.803,3.761,3.773$. Finally, $\mathrm{HGP}(12 \times 16)$ $[[400,16]]$ gives $2318.99$, or $5.797$/q, at $\Delta = 38.00$ with seeds $5.797,5.869,5.833$. For the physical transversal $\mathrm{CNOT}_\times$ routing corollary at $r = 2$, $F_{\mathrm{ent}} \leq 0.4243$ at $6 \times 6$ with $K = 2$, $2.47 \times 10^{-7}$ at $24 \times 24$ with $K = n$, and $2.77 \times 10^{-12}$ at $30 \times 30$ with $K = n$. (3) Variational $\mathbb{R}^d$ geometry and single-copy fidelity: Regular $2m$-gon asymptotic ceilings are $0.7071$ at $m = 2$, $0.6667$ at $m = 3$, $0.6533$ at $m = 4$, $0.6472$ at $m = 5$ with $0$ non-vacuous bipartitions for $m \leq 5$, and $0.6440$ at $m = 6$ with best non-planar bound $0.6000$. The 3D icosahedron at $n = 12, K = 16$ achieves $0.6048 < 2/\pi < 2/3$, fidelity exponent $1.2946$, and $F_{N=10} \leq 0.8120$. Bipartite-$SU(N)$ plaquette-RVB obeys $F \leq 2N^{-(\sqrt{2}-1)}$, giving $0.9522$ at $N = 6$ and $0.7706$ at $N = 10$, with explicit single-copy lower bound $F_{\text{ach}} \geq max(\frac{2}{N(N+1)}, \frac{4}{N^2} 1_{N \geq 4})$, equal to $0.2500$ at $N = 4$, $0.1111$ at $N = 6$, and $0.0400$ at $N = 10$.

(4) Genuine multipartite $|I| \geq 3$ and 3D 4-GHZ web: The 2D hexagon 3-GHZ has $0/31$ non-vacuous cuts and obeys $F \leq 3N^{-0.4880}$, giving $0.9752$ at $N = 10$ against the $A = I$ baseline $F_{\text{ach}} = 3/[N(N + 2)] = 0.0250$. The 3D cube 4-GHZ has $0/127$ non-vacuous cuts, $\Delta(T_{\text{tet}}) = 2.5803$, and $F \leq 3N^{-0.3868}$, giving $0.9807$ at $N = 18$ against the $A = I$ baseline $0.0083$. For the 3D 4-GHZ web on an $L \times L \times L$ qubit lattice with $r = 2$, the $K = 3$ ceiling decays as $F \leq 0.7179$ at $n = 64$, $1.65 \times 10^{-4}$ at $n = 512$, and $5.72 \times 10^{-14}$ at $n = 1728$, while the $K = n$ ceiling decays as $F \leq 0.0282$ at $n = 512$, $8.19 \times 10^{-6}$ at $n = 1000$, and $3.29 \times 10^{-11}$ at $n = 1728$.